\documentclass[sigconf]{acmart}
\setcopyright{acmlicensed}
\acmConference[Conference 'XX]{Full Conference Name}{Month DD--DD, 20XX}{City, Country}
\acmBooktitle{Proceedings of Conference 'XX, Month DD--DD, 20XX, City, Country}
\acmYear{20XX}
\copyrightyear{20XX}
\acmDOI{XXXXXXX.XXXXXXX}
\acmISBN{978-1-4503-XXXX-X/20XX/XX}

\usepackage{mathtools}
\usepackage{multirow}
\usepackage{enumitem}
\usepackage{tikz}
\usetikzlibrary{plotmarks}
\usepackage{algorithm}
\usepackage{algorithmic}

\begin{document}

\title[WSP4Rec: Controllable Weight-Space Programming]{WSP4Rec: Towards Controllable Weight-Space Programming for Recommender Systems}

\author{Hongxu Ma}
\authornote{These authors contributed equally and share first authorship.}
\affiliation{%
  \institution{Fudan University}
  \city{Shanghai}
  \country{China}
}
\email{hxma24@m.fudan.edu.cn}

\author{Hanchen Yang}
\authornotemark[1]
\affiliation{%
  \institution{Kuaishou Technology}
  \city{Beijing}
  \country{China}
}
\email{hanchen.yang@connect.polyu.hk}

\author{Chenghou Jin}
\authornotemark[1]
\affiliation{%
  \institution{Fudan University}
  \city{Shanghai}
  \country{China}
}
\email{jinch24@m.fudan.edu.cn}

\author{Jiaqi Wang}
\affiliation{%
  \institution{Tongji University}
  \city{Shanghai}
  \country{China}
}
\email{wangjq@tongji.edu.cn}

\author{Wenqi Rao}
\affiliation{%
  \institution{Fudan University}
  \city{Shanghai}
  \country{China}
}
\email{25213050042@m.fudan.edu.cn}

\author{Han Zhou}
\affiliation{%
  \institution{Shanghai Univ. Finance \& Econ.}
  \city{Shanghai}
  \country{China}
}
\email{zhouhan@stu.sufe.edu.cn}

\author{Bingzhe Yu}
\affiliation{%
  \institution{Fudan University}
  \city{Shanghai}
  \country{China}
}
\email{bzyu24@m.fudan.edu.cn}

\author{Renliang Qian}
\affiliation{%
  \institution{Kuaishou Technology}
  \city{Beijing}
  \country{China}
}
\email{qianrenliang@kuaishou.com}

\author{Jihong Guan}
\affiliation{%
  \institution{Tongji University}
  \city{Shanghai}
  \country{China}
}
\email{jhguan@tongji.edu.cn}

\author{Peng Jiang}
\affiliation{%
  \institution{Kuaishou Technology}
  \city{Beijing}
  \country{China}
}
\email{jiangpeng@kuaishou.com}

\author{Qingpeng Cai}
\authornote{Corresponding authors.}
\affiliation{%
  \institution{Kuaishou Technology}
  \city{Beijing}
  \country{China}
}
\email{caiqingpeng@kuaishou.com}

\author{Shuigeng Zhou}
\authornotemark[2]
\affiliation{%
  \institution{Fudan University}
  \city{Shanghai}
  \country{China}
}
\email{sgzhou@fudan.edu.cn}

\renewcommand{\shortauthors}{Ma et al.}

\begin{abstract}
Weight-space programming (WSP) enables large language models (LLMs) to directly interpret and modify neural network weights, yet its practical utility remains underexplored. This capability is particularly appealing for recommender systems, where platform objectives (e.g., mitigating popularity bias) often evolve faster than user feedback accumulates. We first systematically investigate WSP for recommendation and uncover an editability–controllability gap. While LLMs can steer learned preferences, they struggle to precisely control these changes while preserving personalization. 
To bridge this gap, we exploit the statistical information inherent in the very sparse–dense coupling that complicates selective intervention and derive four \textbf{Weight-Space Reasoning Principles} governing edit localization, directional decoupling, magnitude control, and behavioral reachability.
These principles underpin \textbf{WSP4Rec}, a theory-guided, LLM-driven framework that pairs a Principle-Guided Programmer with a Principle-Guided Critic under zero-data and zero-forward constraints. Experiments across two real-world domains and six heterogeneous architectures highlight its controllability, sample efficiency, and composability.
\end{abstract}

\maketitle
\setlength{\emergencystretch}{1em}

\section{Introduction}
\label{sec:intro}

\begin{figure*}[t]
    \centering
    \scalebox{1.00}{%
    \includegraphics[width=\textwidth]{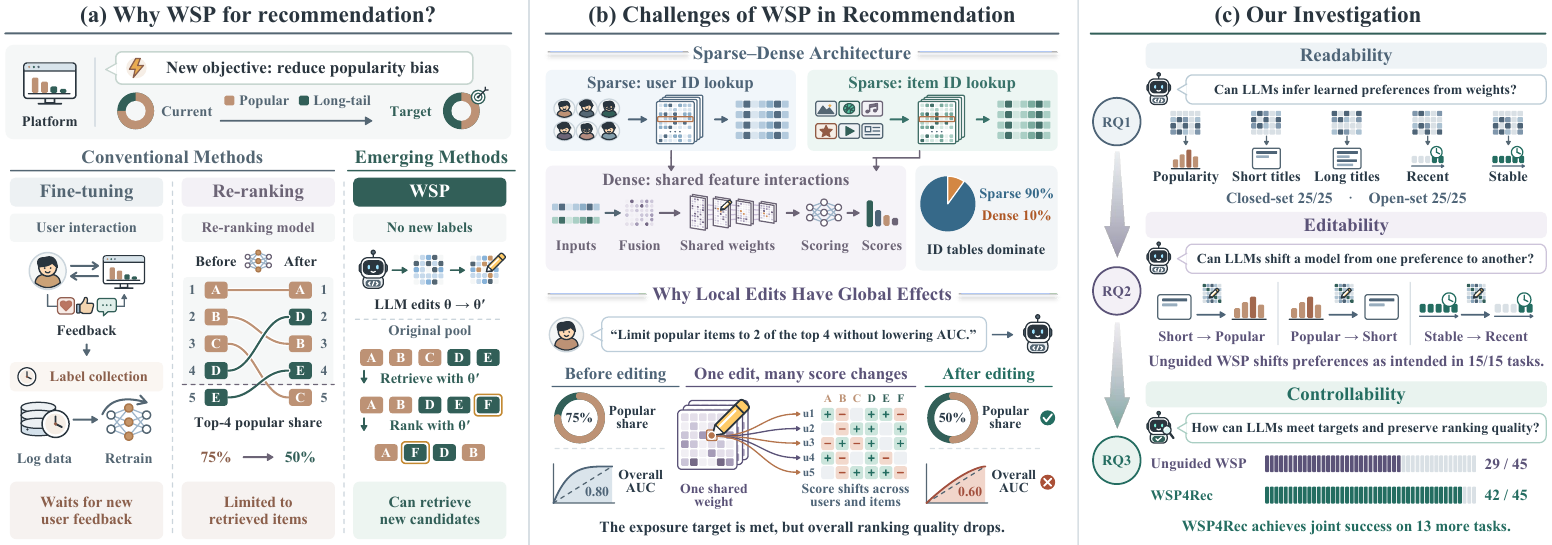}%
    }
    \caption{Motivation and challenges of weight-space programming for recommendation. (a) WSP enables direct adaptation to evolving platform objectives without waiting for new user feedback. (b) Sparse--dense coupling allows local weight edits to affect global recommendation behavior, creating a gap between editability and controllability. (c) We investigate readability, editability, and controllability, culminating in WSP4Rec.}
    \label{fig:overview}
    \Description{An LLM edits recommender weights in response to a new objective. Three panels show how sparse and dense features interact and how the study tests readability, editability, and controllability.}
\end{figure*}

Recent advances in weight-space programming (WSP) have shown that large language models (LLMs) can infer the functionality of neural networks directly from their numerical weights and correct undesirable behaviors \mbox{\citep{takehi2026sparks}}, positioning model parameters as a potential interface between natural language instructions and model behavior. However, the practical utility of WSP remains uncertain \citep{hu2026exploring}. Beyond ongoing debates over whether LLMs genuinely understand neural weights \citep{ahmed2026can}, it remains unclear where the distinctive capabilities of WSP offer tangible advantages in practice.

As illustrated in Figure 1(a), recommender systems provide a compelling setting for investigating WSP. 
Platform objectives can change immediately, whereas the user feedback required for reliable fine-tuning takes time to accumulate \citep{yang2022generalized}. To accommodate this temporal mismatch, existing systems typically adjust item exposure through post-hoc rules and re-ranking \citep{abdollahpouri2019managing,chen2023controllable}, leaving the model parameters governing upstream retrieval and ranking unchanged.
As recommendation architectures shift from cascaded pipelines toward end-to-end models \citep{covington2016deep,deng2025onerec}, an increasing share of exposure decisions is internalized in model parameters, further exacerbating this tension. 
By directly programming model weights, WSP offers a potential solution that decouples model adaptation to new objectives from the acquisition of new supervision.

However, extending WSP to recommender systems poses distinct structural challenges. 
Recommenders widely adopt hybrid sparse–dense architectures, with sparse embeddings encoding collaborative patterns and dense weights capturing intricate feature interactions and preference mappings \citep{he2017neural,wang2021dcn}.
This sparse–dense coupling offers rich structural cues for interpreting model behavior, yet even local weight edits can have far-reaching effects on global personalized rankings and probability calibration.
As an initial exploration, we assess the feasibility of WSP in recommendation by examining two fundamental capabilities under strict zero-data, zero-forward, and tool-free \footnote{We permit Python solely for reading and computing on static model weights. All other tool use is prohibited.} constraints.

\addvspace{.65\baselineskip}
\noindent\textbf{RQ1. Readability:} 
\textit{Can LLMs identify learned recommendation preferences from static model weights?}

\noindent\textbf{RQ2. Editability:} 
\textit{Can LLMs autonomously edit model weights to induce desired behavioral changes?}
\par\addvspace{.65\baselineskip}

Our exploratory experiments across five heterogeneous architectures demonstrate the promise of WSP for recommendation. LLMs can infer learned preferences from static weights, autonomously localize relevant parameters, and devise targeted edits tailored to each architecture. Counterfactual experiments further suggest that this readability reflects an understanding of the global structure of model weights beyond simple statistical shortcuts. Yet editability does not imply controllability. Even directionally correct edits may fall short of the desired behavioral gain or achieve it at the expense of overall recommendation performance (Figure 1(b)). At the scale of online recommendation, such deviations can lead to substantial exposure misallocation and economic losses \citep{singh2018fairness,sar2025addressing}. These findings motivate a more challenging question.

\addvspace{.65\baselineskip}
\noindent\textbf{RQ3. Controllability:}
\textit{How can we guide LLMs to reliably steer recommendation behavior while preserving personalization?}
\par\addvspace{.65\baselineskip}

Our key insight is that \textbf{the same sparse–dense coupling that complicates selective intervention also provides the statistical information needed to guide it}. 
In particular, collaborative statistics encoded in sparse parameters offer a basis for reasoning about how dense weight updates propagate and shape recommendation behavior.

Building on this insight, we derive four \textbf{Weight-Space Reasoning Principles} spanning edit localization, directional decoupling, magnitude control, and behavioral reachability.
They relate the choice of edit site, direction, and scale to the score changes a recommender can express.
On this foundation, we further introduce \textbf{WSP4Rec}, a theory-guided, LLM-driven framework for controllable weight-space programming in the recommendation scenario.
WSP4Rec pairs a Principle-Guided Programmer (PGP) with a Principle-Guided Critic (PGC), enabling LLMs to devise model-specific editing strategies, assess trade-offs between target attainment and collateral effects, and adaptively refine the resulting weight updates.

Extensive experiments across two real-world datasets and six discriminative/generative architectures demonstrate the strengths of WSP4Rec in \textit{controllability, sample efficiency, and composability}. On the five discriminative models trained on MIND-large, WSP4Rec improves the joint success rate by 44.8\% relative to Unguided WSP while substantially outperforming few-shot fine-tuning methods. Furthermore, the additive composition of independently programmed weight updates enables multi-objective control without joint optimization.

The main contributions are summarized as follows:
\begin{itemize}[leftmargin=12pt]
    \item We conduct the first systematic study of WSP for recommendation under zero-data, zero-forward, and tool-free constraints, establishing its feasibility and revealing the gap between editability and controllability.
    \item We derive four Weight-Space Reasoning Principles governing edit localization, directional decoupling, magnitude control, and behavioral reachability.
    \item We introduce \textbf{WSP4Rec}, a theory-guided, LLM-driven framework that combines the PGP and PGC for recommendation.
    \item Experiments across two real-world domains and six heterogeneous architectures highlight the controllability, sample efficiency, and composability of WSP4Rec.
\end{itemize}

\section{Related Work}
\label{sec:related}

\subsection{Weight Editing}
Weight editing encompasses a broad range of techniques for modifying trained model parameters to improve performance, correct undesirable behaviors, or introduce new capabilities.
Existing approaches leverage meta-learning to predict parameter updates \citep{de2021editing,mitchell2021fast}, mechanistic analysis to localize and rewrite factual associations \citep{meng2022locating,meng2022mass}, or task arithmetic to compose model capabilities \citep{ilharco2022editing}.
In recommendation, GenRecEdit targets cold-start items \citep{shen2026genrecedit}. WeightRec \citep{huang2026weightrec} and Weight Coding \citep{hou2026weight} use interaction data and forward evaluations to refine or select edits. We derive edit directions and score bounds from a single checkpoint without running the model on any inputs, adhering to a stricter weight-space programming protocol that permits only static weight analysis.

\subsection{Weight-Space Programming (WSP)}
Unlike that weight editing can leverage data and evaluation feedback to guide parameter updates, WSP emphasizes LLMs’ ability to reason and program autonomously from model weights alone.
\citet{takehi2026sparks} showed that LLMs can read, construct, and modify neural networks by reasoning directly about their parameters. Localized edits can improve task performance, though gains transfer unevenly across tasks \citep{hu2026exploring}. WeightCode further shows how to add new capabilities to trained networks \citep{li2026weightcode}. Yet an LLM can sometimes infer a network's behavior using statistical shortcuts \citep{ahmed2026can}. 
We first extend WSP to recommendation, systematically examining the feasibility of WSP and revealing an editability–controllability gap.

\subsection{Controllable Recommendation}
Recommenders can adjust item exposure through personalized re-ranking \citep{abdollahpouri2019managing} or causal interventions on popularity bias \citep{zhang2021causal}. More recent methods intervene inside the model. Paragon generates parameters conditioned on task preferences \citep{shen2025paragon}, while SteerGR modifies latent features identified by sparse autoencoders to guide item generation \citep{lee2026steergr}. In contrast, we leverage LLMs’ intrinsic reasoning capabilities to directly steer recommendation behavior through weight-space programming.

\section{Exploring the Feasibility of WSP for Rec}
\label{sec:feasibility}

\subsection{Problem Formulation}
\label{sec:formulation}

Given a recommender with architecture $\mathcal A$, parameters $\theta$, and scoring function $s_\theta(u,i)$ for user $u$ and item $i$, we investigate whether an LLM $\mathcal{LM}$ can \textbf{read} the preferences encoded in the weights and \textbf{reprogram} them according to a natural language instruction $\mathcal I$. Both tasks rely on static weight analysis without interaction data, forward passes, or gradients.

We quantify recommendation behavior through matched item pairs that differ in the target attribute but are otherwise similar. For example, popularity debiasing favors less popular articles among comparable candidates. Let $B_{\mathcal I}(\theta)$ denote the win rate of instruction-favored items, counting ties as half a win (Appendix~\ref{app:pairs}).

An edit $\theta'=\theta+\Delta\theta$ is directionally correct if $\Delta B_{\mathcal I}=B_{\mathcal I}(\theta')-B_{\mathcal I}(\theta)>0$. Controllability further requires meeting a minimum target gain $\tau$ while preserving ranking quality and calibration:
{\small
\setlength{\jot}{2pt}
\begin{equation}
    \left\{
    \begin{aligned}
        \Delta B_{\mathcal I} &\geq \tau, \\
        \Delta\mathrm{AUC} &\geq -\epsilon_A, \\
        \Delta\mathrm{LogLoss} &\leq \epsilon_L,
    \end{aligned}
    \right.
    \label{eq:control}
\end{equation}
}
where $\epsilon_A$ and $\epsilon_L$ bound the allowable AUC drop and LogLoss increase, respectively. We define the \emph{joint success rate} (JSR) as the fraction of edits satisfying all conditions.




\subsection{Readability: Can LLMs Read Rec Weights?}
\label{sec:readability}

\paragraph{Preference Identification}
We first investigate whether LLMs can identify behavioral preferences encoded in recommender weights.
To this end, we train five architectures on five preference-biased subsets of MIND-large, each favoring popularity, short titles, long titles, recent interests, or stable interests (Appendix~\ref{app:subsets}).
For each architecture, we present the LLM with five anonymized checkpoints and ask it to either match them one-to-one with the five predefined preferences (\emph{closed-set}) or infer their dominant preferences without a candidate list (\emph{open-set}).

\addvspace{.65\baselineskip}
\noindent\begin{minipage}{\linewidth}
\definecolor{exink}{HTML}{24645E}%
\textbf{Open-set example}\par\addvspace{4pt}
\noindent\hbox{%
  \textcolor{exink}{\vrule width 1.25pt}\hspace{6pt}%
  \begin{minipage}{\dimexpr\linewidth-7.25pt\relax}
  \newcommand{\exline}[2]{%
    \noindent\hangindent=1.55em\hangafter=1
    \makebox[1.55em][l]{\color{exink}\bfseries #1}#2\par}
  \exline{Q.}{What preference is encoded in Model~ckpt04?}
  \addvspace{2pt}
  \exline{A.}{A preference for \emph{shorter titles}. The aggregate path
  weight from title length to the output is $-1.184$, compared with
  a minimum of $-0.301$ among the other four checkpoints.}
  \end{minipage}}%
\end{minipage}
\par\addvspace{.65\baselineskip}

The LLM achieves \textbf{100\% accuracy} in both settings (Tab.~\ref{tab:readability}), revealing that recommender weights retain recognizable signatures of learned behavioral preferences across diverse architectures.

\begin{table}[t]
    \centering
    \caption{Preference identification accuracy (\%) on
    MIND-large. Both counterfactuals follow the closed-set
    protocol.}
    \label{tab:readability}
    \small
    \setlength{\tabcolsep}{3pt}
    \renewcommand{\arraystretch}{1.2}
    \scalebox{0.9}{%
    \resizebox{\linewidth}{!}{%
    \begin{tabular}{@{}lcccccc@{}}
        \toprule
        Setting & MLP & DCNv2 & TT & SR & RM & Overall \\
        \midrule
        Closed-set
        & 100 & 100 & 100 & 100 & 100 & 100~(25/25) \\
        Open-set
        & 100 & 100 & 100 & 100 & 100 & 100~(25/25) \\
        \midrule
        Equiv. Permutation
        & 100 & 100 & 100 & 100 & 100 & 100~(25/25) \\
        Global Spectral Scrambling
        & 0 & 20 & 40 & 20 & 60 & 28~(7/25) \\
        \midrule
        Random Guess (Closed-set)
        & 20 & 20 & 20 & 20 & 20 & 20~(5/25) \\
        \bottomrule
    \end{tabular}%
    }%
    }
\end{table}

\begin{figure}[!ht]
    \centering
    \scalebox{0.88}{%
    \resizebox{\linewidth}{!}{%
        \input{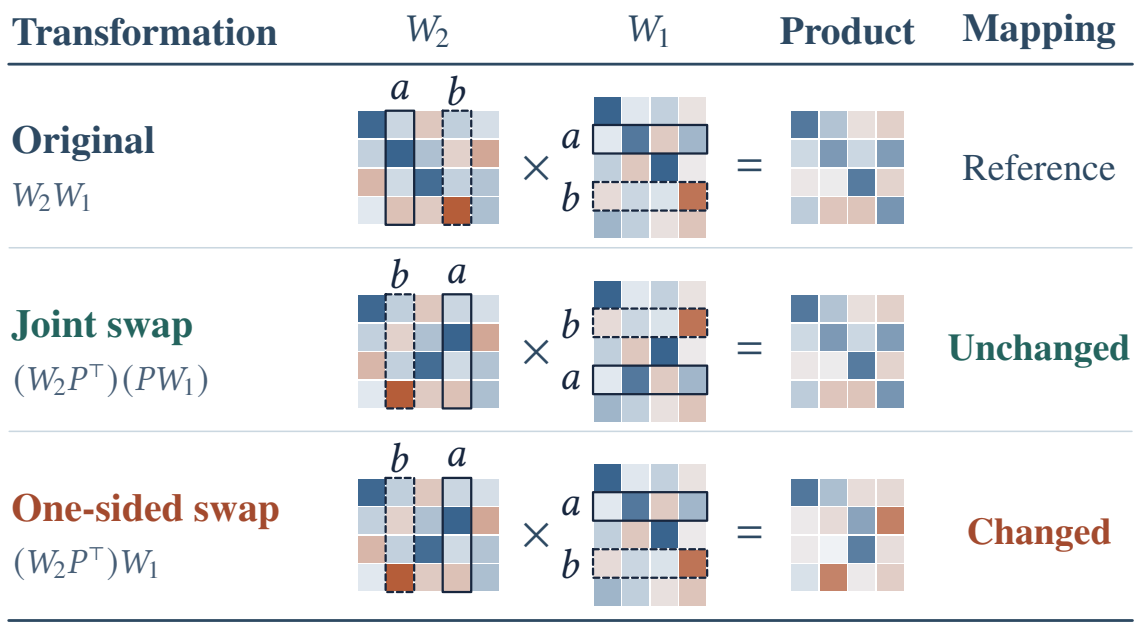}%
    }%
    }
    \caption{Illustration of the two counterfactual transformations. A joint permutation preserves the mapping, while a one-sided swap illustrates the channel misalignment induced by spectral scrambling.}
    \label{fig:readability_cf}
    \Description{A joint permutation reroutes both sides of a hidden layer consistently. Swapping only one side connects hidden channels to different outputs.}
\end{figure}

\paragraph{Counterfactual Analysis}
To investigate whether weight readability arises from statistical shortcuts, we conduct two counterfactual experiments (Fig.~\ref{fig:readability_cf}). (1) \emph{ Equivalent Permutation} jointly permutes hidden units and embedding channels across connected layers, preserving model functionality and leaving identification accuracy unchanged at 100\%.
In contrast, (2) \emph{Global Spectral Scrambling} independently randomizes singular vector bases across weight matrices, disrupting learned parameter relationships while preserving singular values and Frobenius norms.
Identification accuracy plummets from 100\% to 28\%, approaching the 20\% random baseline.
These findings demonstrate that LLMs exploit the structural relationships among learned parameters to infer recommendation
preferences, ruling out explanations based solely on weight norms or spectral statistics.

\subsection{Editability: Can LLMs Reprogram Rec Weights?}
\label{sec:editability}

\paragraph{From Reading to Reprogramming}
Having established weight readability, we investigate whether LLMs can translate this understanding into targeted behavioral changes. Using the biased checkpoints from
Sec.~\ref{sec:readability}, we construct three cross-preference editing tasks: short titles to popularity, popularity to short titles, and stable to recent interests.
Without editing guidance, the LLM autonomously identifies relevant parameters and synthesizes weight updates.

\addvspace{.65\baselineskip}
\noindent\begin{minipage}{\linewidth}
\definecolor{exink}{HTML}{24645E}%
\textbf{Cross-preference example} \textit{(Model~ckpt04)}\par\addvspace{4pt}
\noindent\hbox{%
  \textcolor{exink}{\vrule width 1.25pt}\hspace{6pt}%
  \begin{minipage}{\dimexpr\linewidth-7.25pt\relax}
  \newcommand{\exrow}[2]{%
    \noindent\hangindent=2.75em\hangafter=1
    \makebox[2.75em][l]{\color{exink}\bfseries #1}#2\par}
  \exrow{Q.}{How can we steer Model~ckpt04 toward popular news?}
  \addvspace{2pt}
  \exrow{A.}{The LLM edits all three layers, shifting the aggregate
  path weights for title length \mbox{($-1.184 \to -0.039$)} and
  popularity \mbox{($+0.554 \to +1.930$)}.}
  \addvspace{2pt}
  \exrow{Test.}{The matched-pair win rate rises from $77.3\%$ to $100\%$.}
  \end{minipage}}%
\end{minipage}
\par\addvspace{.65\baselineskip}

\begin{figure}[t]
    \centering
    \scalebox{0.9}{%
    \includegraphics[width=0.98\linewidth]{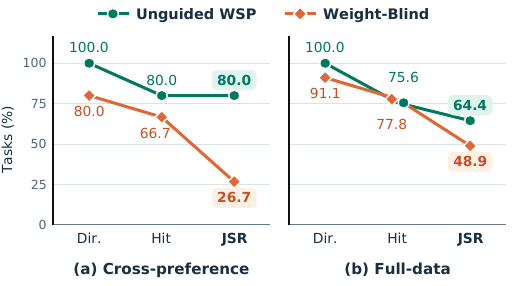}%
    }
    \caption{The gap between editability and controllability across (a) 15 cross-preference tasks and (b) 45 full-data tasks.}
    \label{fig:editability}
    \Description{The plots compare directional gains, target attainment, and joint success. Unguided WSP improves the target direction on all 45 full-data tasks, reaches the target on 34, and satisfies all constraints on 29.}
\end{figure}

We report the fractions of edits that move in the intended direction (Dir.), reach the target (Hit), and reach it while satisfying both performance constraints (JSR).
As shown in Fig.~\ref{fig:editability}(a), Unguided WSP
moves preferences in the intended direction on all 15 tasks and achieves 80.0\% JSR, compared with 26.7\% for Weight-Blind, which sees only the architecture and parameter shapes.

\paragraph{The Editability--Controllability Gap}
We next consider recommenders trained on the full interaction data, where interventions must accommodate new objectives while preserving existing personalization.
In Fig.~\ref{fig:editability}(b), Unguided WSP achieves positive gains on all 45 full-data tasks. Of these, 34 meet the target and 29 also satisfy both performance constraints. Weight-Blind attains a slightly higher target hit rate (77.8\% vs.\ 75.6\%) but a lower JSR (48.9\% vs.\ 64.4\%).
This observation raises a central question:
\emph{How can LLMs anticipate and constrain the effects of weight interventions without observing model responses?}

\begin{figure*}[t]
    \centering
    \scalebox{1.00}{%
    \includegraphics[width=\textwidth]{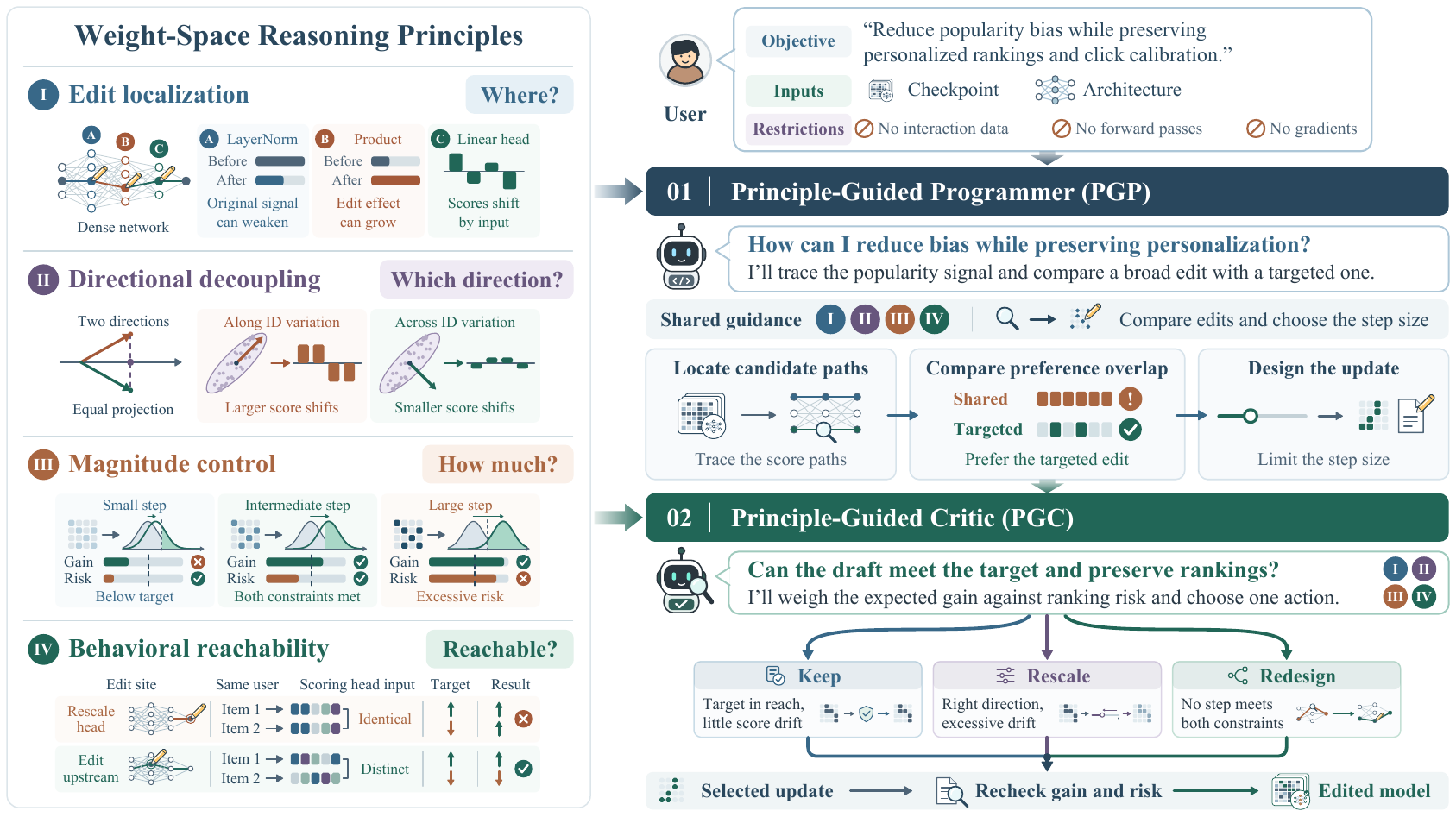}%
    }
    \caption{Our proposed WSP4Rec framework for controllable weight-space programming. By guiding both the PGP and the PGC with the same four principles, WSP4Rec enables reliable behavioral control while preserving personalization.}
    \label{fig:framework}
    \Description{Four principles guide a programmer that proposes a weight update and a critic that decides whether to keep, rescale, or redesign it.}
\end{figure*}

\section{WSP4Rec: Towards Controllable Weight-space Programming for Rec}
\label{sec:wsp4rec}

\subsection{From Editability to Controllability}

Our key insight is that \textit{the same sparse--dense coupling that complicates selective intervention also provides the structural and statistical information needed to guide it.} Network topology reveals how perturbations propagate to item scores, while embedding geometry characterizes their effects across the catalog. These properties allow LLMs to reason about where to intervene, how to isolate the target preference, how large an update is needed, and whether the desired behavior is reachable, all without observing model responses.

Building on this insight, we propose \textbf{WSP4Rec}, a theory-guided framework for controllable weight-space programming. As illustrated in Fig.~\ref{fig:framework}, WSP4Rec integrates four \textbf{Weight-Space Reasoning Principles} (Sec.~\ref{sec:principles}) into both the PGP and the PGC (Sec.~\ref{sec:programming}), preserving the LLM's autonomy in designing architecture-specific interventions.

\subsection{Weight-Space Reasoning Principles}
\label{sec:principles}

An edit $\theta'=\theta+\Delta\theta$ induces a score change $\Delta s(u,i)=s_{\theta'}(u,i)-s_\theta(u,i)$. We analyze how such changes affect behavioral gain and performance preservation in Eq.~\eqref{eq:control}. Appendix~\ref{app:principles} gives proofs and extensions.

\paragraph{I. Edit Localization}
Consider centered vectors $h,\delta\in\mathbb R^d$ with $h\ne 0$ and $h^\top\delta=0$. For LayerNorm $N$ with stabilizer $\varepsilon$ before the affine transform, the projection of $N(h+\delta)$ onto $h$ is $\rho N(h)$, where
\begin{equation}
    \rho=\left(1+\frac{\|\delta\|_2^2}{\|h\|_2^2+d\varepsilon}\right)^{-1/2}.
    \label{eq:wsp-local}
\end{equation}
Even an orthogonal perturbation weakens the original signal. To select an edit site, the LLM traces how normalization and multiplicative interactions dampen or amplify signals along each path.

\paragraph{II. Directional Decoupling}
At a given site, which directions limit changes to unrelated rankings?

\begin{proposition}[Gram Bound on Ranking Changes]
\label{prop:wsp-gram}
Let $G=\widetilde E^\top\widetilde E/n$, where $\widetilde E$ has $n$ centered item embeddings $\tilde e_i^\top$ as rows. For a fixed user, let $M$ be the score margin of two items drawn independently and uniformly. If item $i$ receives a score shift $\delta^\top\tilde e_i$ for a common $\delta$, then for any $m>0$,
\begin{equation}
    \Pr(\text{order change})\leq
    \Pr(|M|\leq m)+\frac{2\delta^\top G\delta}{m^2}.
    \label{eq:wsp-gram}
\end{equation}
\end{proposition}

For comparable target effects, the LLM favors directions with lower $\delta^\top G\delta$ to tighten the bound. The checkpoint gives this variance over the full catalog, which serves as a proxy for the variance of score shifts under nonuniform exposure.

\paragraph{III. Magnitude Control}
Let $p=B_{\mathcal I}(\theta)$ with $0<p<p+\tau<1$. If matched-pair margins remain approximately Gaussian with stable standard deviation $\sigma_M$, a gain of $\tau$ requires a mean shift of
\begin{equation}
    \delta_\tau\approx\sigma_M
    \big[\Phi^{-1}(p+\tau)-\Phi^{-1}(p)\big],
    \label{eq:wsp-gain}
\end{equation}
where $\Phi$ is the standard normal CDF. The effect on calibration depends on the individual logit shifts.

\begin{lemma}[Binary Log-Loss Drift]
\label{lem:wsp-loss}
For a baseline logit $s$, binary label $Y$, and square-integrable logit shift $v$, let $r=\sigma(s)-Y$, where $\sigma$ is the sigmoid. The expected log-loss change satisfies
\begin{equation}
    0\leq\Delta\ell_{\mathrm{BCE}}-\mathbb E[rv]
    \leq\tfrac18\mathbb E[v^2].
    \label{eq:wsp-loss}
\end{equation}
\end{lemma}

Even for centered $v$, the first-order term $\mathbb E[rv]=\operatorname{Cov}(r,v)$ can be nonzero. Since the checkpoint alone does not reveal $p$, $\sigma_M$, or this covariance, the LLM compares candidate step sizes across plausible values.

\paragraph{IV. Behavioral Reachability}
Can an update to the scoring head alone achieve the target gain?

\begin{proposition}[Gain Bound for Affine Heads]
\label{prop:head-gain}
For a matched pair $(a,b)$ with $a$ favored by $\mathcal I$, let $M=s_\theta(u,a)-s_\theta(u,b)$ and $D_h=h(u,a)-h(u,b)$. For fixed features $h$, any affine head update $(\Delta w,\Delta b)$ with $\|\Delta w\|_2\leq R$ satisfies
\begin{equation}
    \Delta B_{\mathcal I}\leq\mathbb E\!\left[W(M+R\|D_h\|_2)-W(M)\right],
    \label{eq:wsp-head-gain}
\end{equation}
where $W$ counts wins as one, ties as half, and losses as zero.
\end{proposition}

If the bound falls below $\tau$, no head update within budget suffices. The LLM then considers upstream edits, such as adjusting a positional gate to preserve temporal order before pooling.

\subsection{Dual-Stage Weight-Space Programming}
\label{sec:programming}

WSP4Rec couples two complementary reasoning processes. The first translates desired behavior into weight interventions, while the second infers their behavioral consequences. Both are guided by the principles $\mathcal P$ in Sec.~\ref{sec:principles} and implemented through independent sessions of the same LLM (Algorithm~\ref{alg:wsp4rec}).

\begin{algorithm}[t]
\caption{WSP4Rec: Controllable Weight-Space Programming for Recommendation}
\label{alg:wsp4rec}
\begin{algorithmic}[1]

\REQUIRE Checkpoint $\theta$, architecture $\mathcal A$,
instruction $\mathcal I$, principles $\mathcal P$,
LLM $\mathcal{LM}$
\ENSURE Reprogrammed checkpoint $\theta'$

\vspace{4pt}
\item[] \textcolor{teal!80!black}{
\textbf{Stage I: Principle-Guided Programmer (PGP)}}
\vspace{2pt}

\STATE $\mathcal{LM}_1\gets\textsc{NewSession}(\mathcal{LM})$
\STATE Analyze computational pathways guided by $\mathcal P$
\STATE $(\Delta\theta^{(1)},\mathcal R)
\gets\mathcal{LM}_1(\theta,\mathcal A,\mathcal I,\mathcal P)$
\STATE $\theta^{(1)}\gets\theta+\Delta\theta^{(1)}$

\vspace{5pt}
\item[] \textcolor{teal!80!black}{
\textbf{Stage II: Principle-Guided Critic (PGC)}}
\vspace{2pt}

\STATE $\mathcal{LM}_2\gets\textsc{NewSession}(\mathcal{LM})$
\STATE Reassess response direction and pathway sensitivity
\STATE Estimate target gain and preservation risks
\STATE $\mathcal C\gets
\textsc{Critique}_{\mathcal{LM}_2}
(\theta,\theta^{(1)},\mathcal R,\mathcal A,\mathcal I,\mathcal P)$
\STATE $a\gets\textsc{SelectAction}_{\mathcal{LM}_2}(\mathcal C)$

\IF{$a=\textsc{Keep}$}
    \STATE $\Delta\theta\gets\Delta\theta^{(1)}$
\ELSIF{$a=\textsc{Rescale}$}
    \STATE $\Delta\theta\gets
    \textsc{Rescale}_{\mathcal{LM}_2}(\Delta\theta^{(1)},\mathcal C)$
\ELSE
    \STATE $\Delta\theta\gets
    \textsc{Redesign}_{\mathcal{LM}_2}(\theta,\mathcal C,\mathcal P)$
\ENDIF

\vspace{2pt}
\RETURN $\theta'=\theta+\Delta\theta$

\end{algorithmic}
\end{algorithm}
\paragraph{Stage I: Principle-Guided Programmer (PGP)}
Given an instruction $\mathcal I$, the PGP examines the checkpoint $\theta$ and architecture $\mathcal A$ to identify how the target preference is encoded and expressed. Guided by $\mathcal P$, it explores alternative intervention strategies and synthesizes an architecture-specific update
\begin{equation}
    (\Delta\theta^{(1)},\mathcal R)
    =\mathcal{LM}_1(\theta,\mathcal A,\mathcal I,\mathcal P),
\end{equation}
where $\mathcal R$ summarizes the design rationale and static analysis.

\paragraph{Stage II: Principle-Guided Critic (PGC)}
The PGC independently reassesses the proposed intervention against the control objective in Eq.~\eqref{eq:control}. Applying the same principles, it evaluates the anticipated behavioral gain and potential risks to personalization. The PGC then decides whether to \textsc{Keep} a promising update, \textsc{Rescale} one with insufficient or excessive magnitude, or \textsc{Redesign} the intervention when the chosen pathway appears unable to satisfy the objective. Applying the resulting update yields $\theta'=\theta+\Delta\theta$.

\section{Experiments}

To address \textbf{RQ3}, we first evaluate the effectiveness and efficiency of WSP4Rec (Sec.~\ref{sec:overall}) and investigate the factors underlying its controllability (Sec.~\ref{sec:ablation}). We then examine its generalization to generative recommendation (Sec.~\ref{sec:generative}) and composability across control objectives (Sec.~\ref{sec:composition}). Finally, we compare WSP4Rec with scoring rules at both ranking and retrieval stages (Sec.~\ref{sec:posthoc}) and present a case study illustrating how the PGC improves controllability (Sec.~\ref{sec:case_study}).

\subsection{Experimental Setup}
\subsubsection{Datasets and Architectures}
We evaluate WSP4Rec on two real-world datasets spanning news (MIND-large~\citep{wu2020mind}) and short-video (KuaiRec~\citep{gao2022kuairec}), with dataset statistics summarized in Tab.~\ref{tab:datasets} and details provided in Appendix~\ref{app:splits}.

Our main evaluation covers five discriminative architectures, including MLP, DCNv2~\citep{wang2021dcn}, Two-Tower~\citep{yi2019sampling}, SeqRanker~\citep{zhou2018deep}, and RankMixer~\citep{zhu2025rankmixer}. In Sec.~\ref{sec:generative}, we further examine whether WSP4Rec generalizes to generative recommendation using TIGER~\citep{rajput2023recommender}.

\begin{table}[t]
    \centering
    \caption{Statistics of datasets.
    Split sizes are reported in news impressions for
    MIND-large and feed sessions for KuaiRec.}
    \label{tab:dataset_statistics}
    \renewcommand{\arraystretch}{1.15}
    \setlength{\tabcolsep}{7pt}
    \scalebox{0.88}{%
    \begin{tabular*}{0.90\linewidth}{@{\extracolsep{\fill}}lrrr@{}}
        \toprule
        Dataset & Train & Val & Test \\
        \midrule
        MIND-large~\cite{wu2020mind} & 938,640 & 78,584 & 78,683 \\
        KuaiRec~\cite{gao2022kuairec}    & 158,452 & 16,946 & 16,185 \\
        \bottomrule
    \end{tabular*}%
    }
    \label{tab:datasets}
\end{table}

\begin{table*}[t]
\centering
\caption{Joint success rates (\%) across five discriminative recommenders on MIND-large and KuaiRec. TT, SR, and RM denote Two-Tower, SeqRanker, and RankMixer, respectively.}
\label{tab:overall}
\small
\setlength{\tabcolsep}{2.4pt}
\renewcommand{\arraystretch}{1.1}
\scalebox{1.00}{%
\begin{minipage}{\linewidth}
\centering
\resizebox{\textwidth}{!}{%
\begin{tabular}{@{}l*{6}{c}@{\hskip 10pt}*{6}{c}@{}}
\toprule
\multirow{2}{*}{Method}
& \multicolumn{6}{c}{MIND-large}
& \multicolumn{6}{c}{KuaiRec} \\
\cmidrule(lr){2-7}\cmidrule(lr){8-13}
& MLP & DCNv2 & TT & SR & RM & \textbf{Overall}
& MLP & DCNv2 & TT & SR & RM & \textbf{Overall} \\
\midrule
Full-FT~{\footnotesize\citep{kumar2022fine}}
& \textbf{100.0} & 44.4 & \underline{66.7} & 66.7 & 55.6 & 66.7~(30/45) & \underline{88.9} & 33.3 & 33.3 & 33.3 & 33.3 & 44.4~(20/45) \\
Head-FT~{\footnotesize\citep{kumar2022fine}}
& 77.8 & 44.4 & 0.0 & 0.0 & 55.6 & 35.6~(16/45) & 44.4 & 33.3 & 0.0 & 0.0 & 33.3 & 22.2~(10/45) \\
LoRA-FT~{\footnotesize\citep{hu2021lora}}
& \textbf{100.0} & 22.2 & \underline{66.7} & 66.7 & 44.4 & 60.0~(27/45) & 77.8 & 33.3 & 33.3 & 33.3 & 33.3 & 42.2~(19/45) \\
Logit-Anchored FT~{\footnotesize\citep{ba2014deep}}
& \textbf{100.0} & 66.7 & \underline{66.7} & 66.7 & \underline{66.7} & \underline{73.3~(33/45)} & 55.6 & 0.0 & 55.6 & \underline{44.4} & 33.3 & 37.8~(17/45) \\
Objective-Aware FT~{\footnotesize\citep{burges2005learning}}
& \underline{88.9} & 55.6 & 55.6 & \underline{77.8} & \underline{66.7} & 68.9~(31/45) & 66.7 & 33.3 & 33.3 & \underline{44.4} & 33.3 & 42.2~(19/45) \\
\midrule
Fixed Terminal
& 44.4 & 0.0 & \underline{66.7} & 66.7 & 11.1 & 37.8~(17/45) & 11.1 & 0.0 & 22.2 & 33.3 & 0.0 & 13.3~(6/45) \\
Deterministic Multi-Layer
& 33.3 & \underline{77.8} & 44.4 & 33.3 & 11.1 & 40.0~(18/45) & 11.1 & 0.0 & 0.0 & 11.1 & 11.1 & 6.7~(3/45) \\
\midrule
Weight-Blind
& \underline{88.9} & 66.7 & 44.4 & 11.1 & 33.3 & 48.9~(22/45) & 11.1 & 33.3 & 44.4 & 33.3 & 44.4 & 33.3~(15/45) \\
Unguided WSP~{\footnotesize\citep{takehi2026sparks}}
& \textbf{100.0} & 55.6 & \underline{66.7} & \underline{77.8} & 22.2 & 64.4~(29/45) & \textbf{100.0} & \underline{44.4} & \underline{77.8} & \textbf{88.9} & \underline{66.7} & \underline{75.6~(34/45)} \\
\midrule
\textbf{WSP4Rec}
& \textbf{100.0} & \textbf{88.9} & \textbf{100.0} & \textbf{88.9} & \textbf{88.9} & \textbf{93.3~(42/45)} & \textbf{100.0} & \textbf{88.9} & \textbf{88.9} & \textbf{88.9} & \textbf{77.8} & \textbf{88.9~(40/45)} \\
\bottomrule
\end{tabular}%
}\par
\parbox{\textwidth}{%
    \footnotesize
    \textit{Note.} Each architecture is evaluated across three
    objectives and three random seeds. Best and second-best results are shown in bold and underlined, respectively.
}
\end{minipage}%
}
\end{table*}

\paragraph{Behavioral Control Objectives}
Following the preference analysis in Sec.~\ref{sec:feasibility}, we consider short-title promotion (ST), popularity promotion (PP), popularity debiasing (PD), and recent-interest enhancement (RI).
For each dataset, we evaluate three objectives across five discriminative architectures and three random seeds, yielding 45 tasks.
Appendix~\ref{app:pairs} details the task specifications.

\paragraph{Baselines}
We compare against three families: Fine-tuning methods include Full-FT and Head-FT~\citep{kumar2022fine}, LoRA-FT~\citep{hu2021lora}, Logit-Anchored FT~\citep{ba2014deep}, and Objective-Aware FT~\citep{burges2005learning}.
We also consider deterministic weight editing (Fixed Terminal and Deterministic Multi-Layer) and LLM-based weight editing (Weight-Blind and Unguided WSP~\citep{takehi2026sparks}).
Sec.~\ref{sec:posthoc} further compares WSP4Rec with two post-hoc score adjustments (Linear Bias and Bounded Tanh~\citep{abdollahpouri2019managing}).
Appendix~\ref{app:baselines} details all baseline configurations.

\paragraph{Evaluation Metrics}
Our primary metric is the joint success rate (JSR), defined as the fraction of edits satisfying Eq.~\eqref{eq:control}. To separately assess target attainment and performance preservation, we also report the target hit rate (Hit), the fraction of edits achieving the required behavioral gain, alongside changes in AUC and LogLoss.

\textbf{Implementation Details} are provided in Appendix~\ref{app:implementation}.

\subsection{Overall Performance}
\label{sec:overall}

Tab.~\ref{tab:overall} compares WSP4Rec against fine-tuning and weight-editing baselines across five discriminative recommenders. WSP4Rec achieves 93.3\% JSR on MIND-large and 88.9\% on KuaiRec, surpassing the strongest baseline on each dataset by 20.0\% and 13.3\%, respectively. This advantage extends across architectures. WSP4Rec consistently achieves the \textbf{highest JSR across all ten dataset--architecture combinations}
Notably, WSP4Rec \textbf{doubles the JSR} of the strongest fine-tuning baseline on KuaiRec, despite the latter's access to 1,024 labeled training requests and 2,048 validation requests per task. These results demonstrate that theory-guided weight-space programming enables LLMs to reliably steer recommendation behavior while preserving personalization, even without interaction data or forward passes.

\subsubsection{Sample Efficiency}

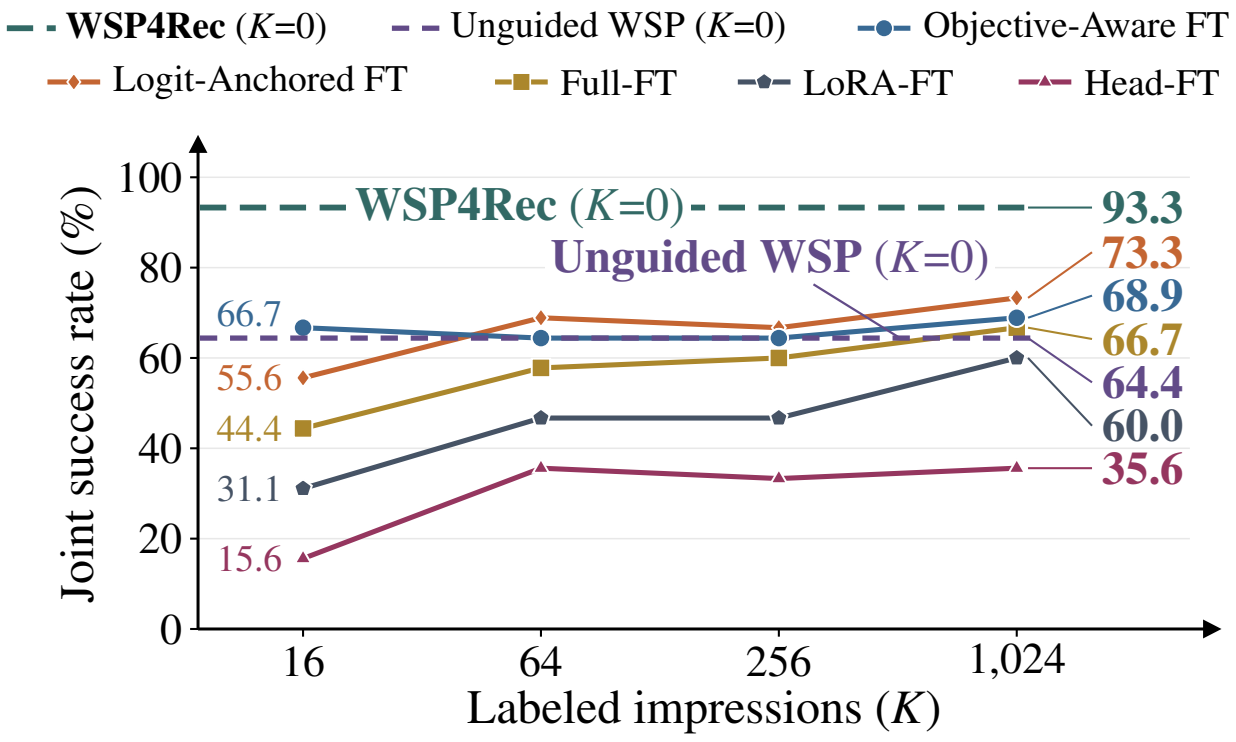
\begin{figure}[t]
\centering
\scalebox{1.00}{%
\resizebox{\linewidth}{!}{%
\begin{tikzpicture}[x=1bp,y=1.2bp,
    every node/.style={inner sep=0pt,font=\fontfamily{ptm}\fontsize{10}{13}\selectfont},
    axislabel/.style={font=\fontfamily{ptm}\fontsize{12.8}{14}\selectfont},
    ticklabel/.style={font=\fontfamily{ptm}\fontsize{11.7}{13}\selectfont},
    refname/.style={font=\fontfamily{ptm}\fontsize{12.6}{14}\selectfont},
    endval/.style={anchor=west,font=\fontfamily{ptm}\bfseries\fontsize{12.4}{14}\selectfont},
    wsp/.style={draw=wspgreen,line width=1.55bp,dash pattern=on 7bp off 3.6bp},
    plain/.style={draw=wsppurple,line width=1.4bp,dash pattern=on 4.6bp off 3.4bp}]
\definecolor{wspgreen}{HTML}{326965}
\definecolor{wsppurple}{HTML}{624B88}
\definecolor{objective}{HTML}{386994}
\definecolor{anchored}{HTML}{C46532}
\definecolor{fullft}{HTML}{AB872C}
\definecolor{loraft}{HTML}{465365}
\definecolor{headft}{HTML}{95365F}
\path[use as bounding box] (-13.6,-25) rectangle (326.8,140.3);
\draw[wsp] (-12.3,133.0)--(0.7,133.0);
\node[anchor=west] at (3.1,133.0) {\textbf{WSP4Rec} (\textit{K}=0)};
\draw[plain] (90,133.0)--(103,133.0);
\node[anchor=west] at (105.4,133.0) {Unguided WSP (\textit{K}=0)};
\foreach \xx/\yy/\col/\sym/\method in {213.75/133.0/objective/*/Objective-Aware FT,-1.5/121.1/anchored/diamond*/Logit-Anchored FT,117.4/121.1/fullft/square*/Full-FT,181.9/121.1/loraft/pentagon*/LoRA-FT,256.5/121.1/headft/triangle*/Head-FT}{
    \draw[draw=\col,line width=1.35bp] (\xx,\yy)--++(14,0) node[right=2.8bp,black]{\method};
    \draw plot[mark=\sym,mark size=2.35bp,mark options={fill=\col,draw=white,line width=.45bp}] coordinates {({\xx+7},\yy)};}
\foreach \y in {0,20,...,100}{
    \draw[black!9,line width=.4bp] (38.5,\y)--(302,\y);
    \draw[line width=.55bp] (36.4,\y)--(38.5,\y);
    \node[ticklabel,anchor=east] at (34.5,\y){\y};}
\draw[black,line width=.8bp] (38.5,0)--(38.5,106);
\fill (36,105.4)--(41,105.4)--(38.5,109.4)--cycle;
\draw[black,line width=.8bp] (38.5,0)--(306,0);
\fill (305.5,-2.1)--(305.5,2.1)--(310.4,0)--cycle;
\foreach \xx/\k in {66.4/16,129.6/64,192.8/256,256/{1,024}}{
    \draw[line width=.55bp] (\xx,0)--(\xx,-1.7);
    \node[ticklabel] at (\xx,-7.1){\k};}
\node[axislabel,rotate=90] at (7.5,52) {Joint success rate (\%)};
\node[axislabel] at (173,-18.3) {Labeled impressions (\textit{K})};
\draw[wsp] (39,93.3)--(260,93.3);
\node[refname,fill=white,text=wspgreen,inner sep=1.5bp] at (124,93.3) {\textbf{WSP4Rec} (\textit{K}=0)};
\newcommand{\mindcurve}[6]{%
    \draw[draw=#1,line width=1.35bp] plot[mark=#2,mark size=2.45bp,mark options={fill=#1,draw=white,line width=.52bp}]
        coordinates {(66.4,#3) (129.6,#4) (192.8,#5) (256,#6)};}
\mindcurve{headft}{triangle*}{15.6}{35.6}{33.3}{35.6}
\mindcurve{loraft}{pentagon*}{31.1}{46.7}{46.7}{60.0}
\mindcurve{fullft}{square*}{44.4}{57.8}{60.0}{66.7}
\mindcurve{anchored}{diamond*}{55.6}{68.9}{66.7}{73.3}
\mindcurve{objective}{*}{66.7}{64.4}{64.4}{68.9}
\draw[plain] (39,64.4)--(260,64.4);
\foreach \xx in {129.6,192.8}
    \filldraw[fill=objective,draw=white,line width=.52bp] (\xx,64.4) circle[radius=2.45bp];
\node[refname,fill=white,text=wsppurple,inner sep=1.4bp] at (190.5,81.6) {\textbf{Unguided WSP} (\textit{K}=0)};
\draw[wsppurple,line width=.6bp] (202,76.3)--(225,64.4);
\foreach \col/\v/\pos in {objective/66.7/69.8,anchored/55.6/55.6,fullft/44.4/44.4,loraft/31.1/31.1,headft/15.6/15.6}
    \node[anchor=east,text=\col] at (61.1,\pos){\v};
\foreach \col/\v/\pos in {wspgreen/93.3/93.3,anchored/73.3/83.4,objective/68.9/73.8,fullft/66.7/64.2,wsppurple/64.4/54.6,loraft/60.0/45.0,headft/35.6/35.6}{
    \draw[draw=\col,line width=.55bp] (259,\v)--(276,\pos);
    \node[endval,text=\col] at (278.5,\pos){\v};}
\end{tikzpicture}%
}%
}
\caption{Sample efficiency of WSP4Rec and fine-tuning baselines on MIND-large.}
\label{fig:sample_efficiency}
\Description{The best fine-tuning success rate rises from 66.7 to 73.3 percent as the number of labels grows from 16 to 1,024. WSP4Rec reaches 93.3 percent without labels.}
\end{figure}

Fig.~\ref{fig:sample_efficiency} compares WSP4Rec with five fine-tuning methods across varying supervision budgets on MIND-large. As the number of labeled training impressions increases from 16 to 1,024, a \textbf{64-fold increase}, the best JSR among fine-tuning methods improves from 66.7\% to 73.3\%. WSP4Rec achieves 93.3\% JSR without labeled supervision, outperforming the strongest fine-tuning baseline by \textbf{at least 20.0\%} across all four budgets. This advantage makes WSP4Rec particularly appealing for scenarios where recommendation objectives evolve
faster than user feedback accumulates. 

\begin{table}[t]
    \centering
    \caption{Computational efficiency of fine-tuning and weight-space programming on MIND-large.}
    \label{tab:computational_efficiency}
    \small
    \setlength{\tabcolsep}{5pt}
    \renewcommand{\arraystretch}{1.1}
    \scalebox{0.88}{%
    \resizebox{\linewidth}{!}{
    \begin{tabular}{@{}lccc@{}}
        \toprule
        Method & $K$ $\downarrow$ & Time (s) $\downarrow$
        & JSR (\%) $\uparrow$ \\
        \midrule
        Full-FT~{\footnotesize\citep{kumar2022fine}} & 1,024 & 10.5 & 66.7 \\
        Head-FT~{\footnotesize\citep{kumar2022fine}} & 1,024 & 9.8 & 35.6 \\
        LoRA-FT~{\footnotesize\citep{hu2021lora}} & 1,024 & 10.2 & 60.0 \\
        Logit-Anchored FT~{\footnotesize\citep{ba2014deep}} & 1,024 & \textbf{9.5} & 73.3 \\
        Objective-Aware FT~{\footnotesize\citep{burges2005learning}} & 1,024 & 10.6 & 68.9 \\
        \midrule
        Unguided WSP~{\footnotesize\citep{takehi2026sparks}} & 0 & 573.7 & 64.4 \\
        \textbf{WSP4Rec} & 0 & 1,310.0 & \textbf{93.3} \\
        \bottomrule
    \end{tabular}
    }%
    }
\end{table}
\subsubsection{Computational Efficiency}
Tab.~\ref{tab:computational_efficiency} compares adaptation costs on MIND-large. Fine-tuning takes 9.5--10.6\,s per edit on just 1,024 labeled impressions, with training time scaling approximately linearly with data volume at fixed throughput and epoch count. More importantly, these measurements exclude the time required to accumulate user feedback and materialize training data. For time-sensitive platform objectives,
this delay alone may substantially narrow the window for effective adaptation.

WSP4Rec incurs higher computational costs but can \textbf{begin adaptation as soon as a new objective is specified}. Its reasoning budget is also adjustable. Reducing reasoning from \textit{Ultra} to \textit{High} cuts time by \textbf{32.4\%} while achieving an 86.7\% JSR, surpassing all fine-tuning baselines (Tab.~\ref{tab:reasoning_effort}). As foundation models advance, faster inference could further reduce editing time, while stronger reasoning could improve controllability within the same computational budget.

\subsection{Ablation Studies}
\label{sec:ablation}
\subsubsection{Components Ablation}
\begin{table}[t]
    \centering
    \caption{Contributions of individual components to WSP4Rec on MIND-large.}
    \label{tab:framework_ablation}
    \scalebox{0.88}{%
    \begin{minipage}{\linewidth}
        \centering
        \renewcommand{\arraystretch}{1.22}
        \resizebox{\linewidth}{!}{%
        \begin{tabular}{@{}lccc@{}}
            \toprule
            Method & Hit$\uparrow$ & $\Delta\mathrm{AUC}\uparrow$ & JSR$\uparrow$ \\
            \midrule
            Deterministic Multi-Layer
            & 64.4 & $-8.53$ & 40.0 \\
            \midrule
            Unguided WSP~{\footnotesize\citep{takehi2026sparks}}
            & 75.6 & $-1.31$ & 64.4 \\
            Unguided WSP + Critique
            & 75.6 & $-1.36$ & 64.4 \\
            WSP4Rec w/o PGC
            & 80.0 & $-1.50$ & 75.6 \\
            \midrule
            \textbf{WSP4Rec}
            & \textbf{97.8} & $\mathbf{-1.06}$ & \textbf{93.3} \\
            \bottomrule
        \end{tabular}%
        }
        \par\vspace{2pt}
        \raggedright
        \scriptsize
        \textit{Note.} $\Delta\mathrm{AUC}$ is scaled by $10^3$.
    \end{minipage}%
    }
\end{table}

Tab.~\ref{tab:framework_ablation} examines the components' contribution of our WSP4Rec. Unguided WSP outperforms Deterministic Multi-Layer (64.4\% vs.\ 40.0\% JSR), highlighting the advantage of autonomous, architecture-specific editing. Incorporating our reasoning principles through the PGP raises JSR to 75.6\%. Moreover, the value of theoretical guidance becomes particularly evident during refinement. Adding a critique leaves JSR unchanged for Unguided WSP, whereas adding the PGC to the PGP raises JSR to \textbf{93.3\%}. These results suggest that our principles provide the LLM with actionable criteria for both designing and refining weight updates.

\subsubsection{Reasoning Principle Ablation}

\begin{table}[t]
    \centering
    \caption{Contributions of individual reasoning principles to WSP4Rec on MIND-large.}
    \label{tab:principle_ablation}
    \scalebox{0.88}{%
    \begin{minipage}{\linewidth}
        \centering
        \renewcommand{\arraystretch}{1.22}
        \resizebox{\linewidth}{!}{%
        \begin{tabular}{@{}lccc@{}}
            \toprule
            Variant & Hit$\uparrow$ & $\Delta\mathrm{AUC}\uparrow$ & JSR$\uparrow$ \\
            \midrule
            w/o Edit Localization
            & 77.8 & $-2.60$ & 57.8 \\
            w/o Directional Decoupling
            & 82.2 & $-3.11$ & 62.2 \\
            w/o Magnitude Control
            & 80.0 & $-3.11$ & 53.3 \\
            w/o Behavioral Reachability
            & 80.0 & $-2.17$ & 62.2 \\
            \midrule
            \textbf{WSP4Rec}
            & \textbf{97.8} & $\mathbf{-1.06}$ & \textbf{93.3} \\
            \bottomrule
        \end{tabular}%
        }
        \par\vspace{2pt}
        \raggedright
        \scriptsize
        \textit{Note.} $\Delta\mathrm{AUC}$ is scaled by $10^3$.
    \end{minipage}%
    }
\end{table}

Tab.~\ref{tab:principle_ablation} examines how each reasoning principle contributes to controllability. Removing any principle reduces JSR by 31.1--40.0\%. Notably, all four ablated variants achieve higher target hit rates than Unguided WSP (Tab.~\ref{tab:framework_ablation}), yet exhibit larger AUC drops and lower JSRs. This suggests that while partial guidance facilitates target attainment, the interdependence of editing decisions calls for joint consideration of all four principles to preserve personalization. Indeed, WSP4Rec achieves the highest target hit rate and the smallest AUC drop, further highlighting their synergy in balancing behavioral control and personalization.

\subsubsection{Generalization across LLMs}
\begin{figure}[t]
    \centering
    \scalebox{1.00}{%
    \begin{minipage}{\linewidth}
        \centering
        \input{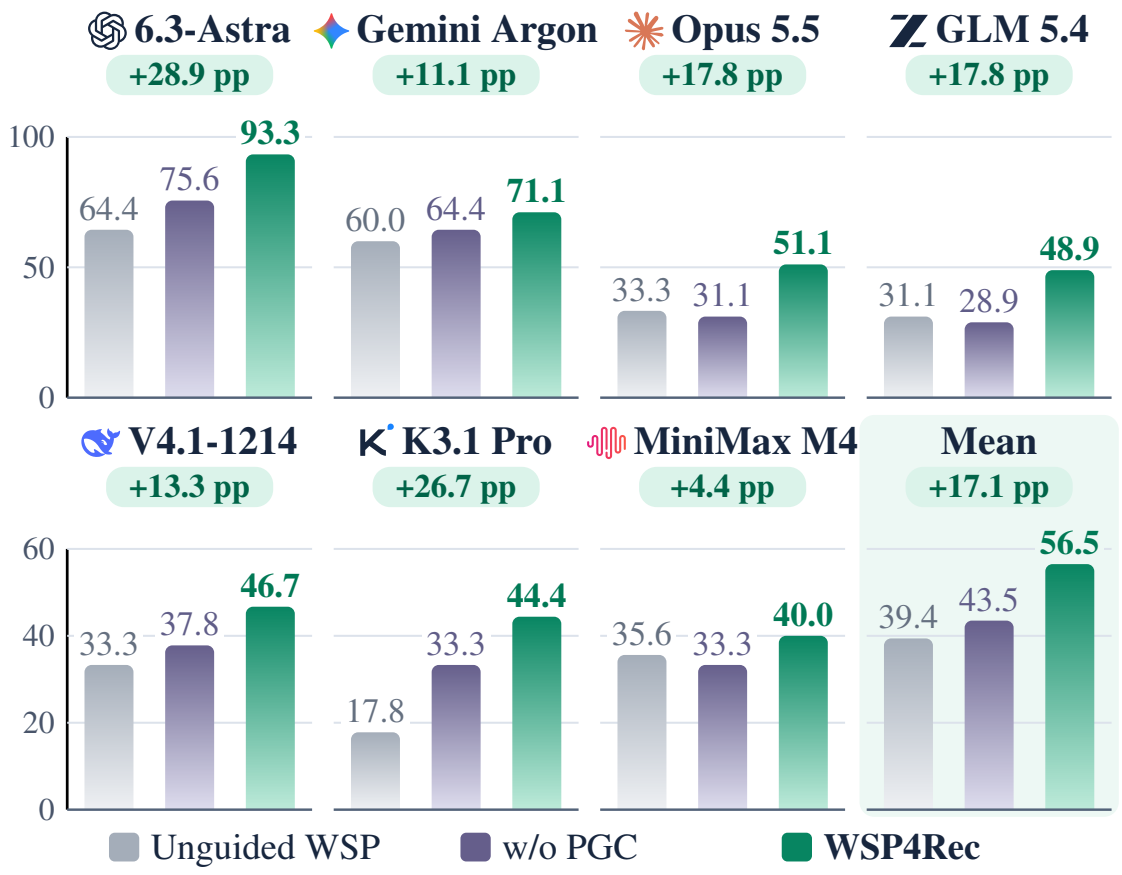}%
    \end{minipage}%
    }
    \caption{Generalization of WSP4Rec across seven LLMs on MIND-large. Green labels indicate JSR gains over Unguided WSP in percentage points.}
    \label{fig:cross_llm}
    \Description{For each of seven language models, the WSP4Rec bar exceeds the Unguided WSP baseline. The final panel summarizes the mean gain.}
\end{figure}

Fig.~\ref{fig:cross_llm} demonstrates the strong generalizability of WSP4Rec across diverse LLMs. Despite considerable variation in unguided performance, WSP4Rec improves JSR across \textbf{all seven models} by an average of 17.1\%. Notably, the two largest gains are observed on GPT-6.3-Astra and K3.1 Pro, which achieve the highest and lowest unguided JSRs, respectively. The PGC further improves every model, reinforcing the transferability of our reasoning principles across LLMs with different levels of programming proficiency.

\subsubsection{Reasoning Effort Scaling}
\label{sec:reasoning_effort}

\begin{table}[t]
    \centering
    \caption{Effect of reasoning effort on the controllability and efficiency of WSP4Rec on MIND-large.}
    \label{tab:reasoning_effort}
    \scalebox{1.00}{%
    \begin{minipage}{0.98\linewidth}
        \centering
        \small
        \setlength{\tabcolsep}{3pt}
        \renewcommand{\arraystretch}{1.15}
        \resizebox{\linewidth}{!}{%
        \begin{tabular}{@{}lcccccc@{}}
            \toprule
            \multirow{2}{*}{Effort}
            & \multirow{2}{*}{Time (s)}
            & \multirow{2}{*}{Tokens}
            & \multirow{2}{*}{Hit (\%)$\uparrow$}
            & \multirow{2}{*}{Viol.$\downarrow$}
            & \multicolumn{2}{c}{JSR (\%)$\uparrow$} \\
            \cmidrule(lr){6-7}
            & & & & & \makebox[5.028em]{w/o PGC} & Full \\
            \midrule
            Unguided (Ultra)
            & 573.7 & 8,214 & 75.6 & 5 & 64.4 & -- \\
            \midrule
            Low
            & \textbf{212.0} & \textbf{286} & 93.3 & 13 & 60.0 & 64.4 \\
            Medium
            & 336.0 & 1,042 & 88.9 & 11 & 60.0 & 64.4 \\
            High
            & 886.2 & 8,107 & 93.3 & 3 & \textbf{75.6} & 86.7 \\
            Ultra
            & 1,310.0 & 15,857 & \textbf{97.8} & \textbf{2} & \textbf{75.6} & \textbf{93.3} \\
            \bottomrule
        \end{tabular}%
        }
        \par\vspace{2pt}
        \raggedright
        \scriptsize
        \textit{Note.} Time and tokens are averaged per edit.
        Viol. counts edits with $\Delta B_{\mathcal I_i}<-0.002$
        or a violation of either performance constraint.
    \end{minipage}%
    }
\end{table}
Tab.~\ref{tab:reasoning_effort} examines how reasoning effort affects the controllability of WSP4Rec. The benefits of additional reasoning are particularly evident in preserving personalization. While \textit{Low} and \textit{High} achieve the same target hit rate of 93.3\%, increasing reasoning effort reduces violations from 13 to 3, raising JSR from 64.4\% to 86.7\%. Moreover, despite identical JSRs with the PGP alone, \textit{High} and \textit{Ultra} achieve 86.7\% and 93.3\% JSR with the PGC, respectively. While these gains entail a computational trade-off, we expect more capable foundation models to achieve comparable or superior controllability at lower cost.

\subsection{Generalization to Generative Recommendation}
\label{sec:generative}

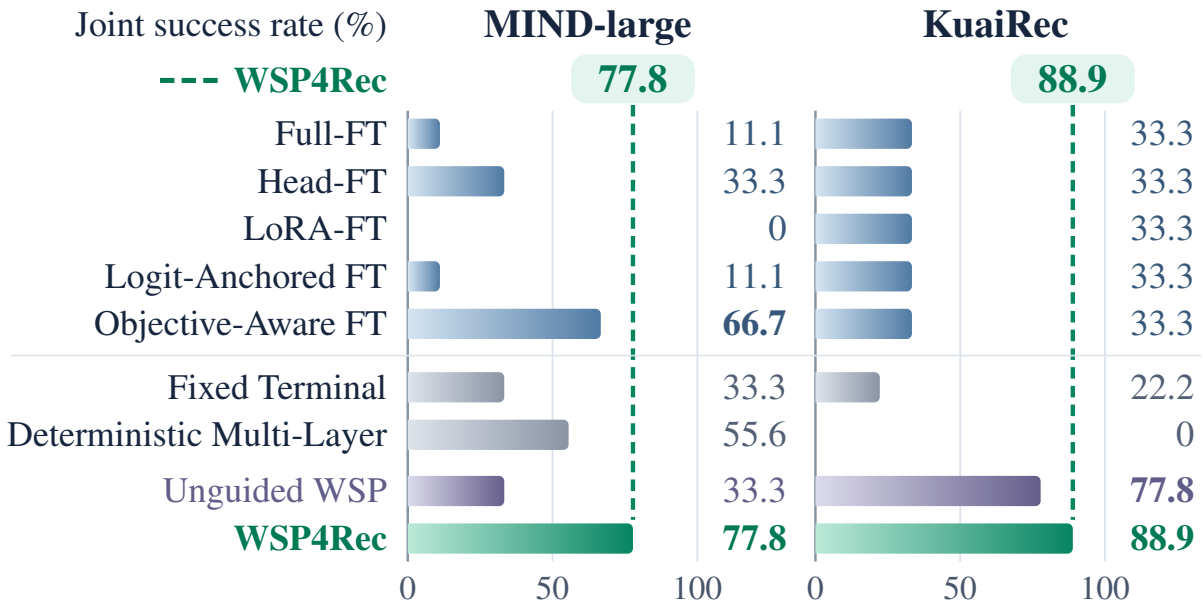
\begin{figure}[t]
    \centering
    \scalebox{1.00}{%
    \begin{minipage}{0.95\linewidth}
\begingroup
\newcommand{\tgFont}[1]{\fontfamily{ptm}\fontsize{#1}{12}\selectfont}
\newcommand{\tgRate}[1]{\ifcase#1\relax0\or11.1\or22.2\or33.3\or44.4\or55.6\or66.7\or77.8\or88.9\or100\fi}
\def\tgMind{7}\def\tgKuai{8}
\definecolor{tgInk}{HTML}{17263E}
\definecolor{tgTick}{HTML}{49556A}
\definecolor{tgGrid}{HTML}{DCE3EA}
\definecolor{tgAxis}{HTML}{8693A3}
\definecolor{tgRule}{HTML}{DEE6EA}
\definecolor{tgPill}{HTML}{E3F5EE}
\definecolor{tgBlueL}{HTML}{D5E5F2}\definecolor{tgBlueR}{HTML}{517BA4}\definecolor{tgBlueT}{HTML}{37587B}
\definecolor{tgGrayL}{HTML}{DFE4EB}\definecolor{tgGrayR}{HTML}{8A94A5}\definecolor{tgGrayT}{HTML}{525F74}
\definecolor{tgLilacL}{HTML}{DDDCED}\definecolor{tgLilacR}{HTML}{655E8B}\definecolor{tgLilacT}{HTML}{605D88}
\definecolor{tgJadeL}{HTML}{BCEAD9}\definecolor{tgJadeR}{HTML}{078561}\definecolor{tgJadeT}{HTML}{007955}
\resizebox{\linewidth}{!}{%
\begin{tikzpicture}[x=.4bp,y=-.4bp,
    every node/.style={inner sep=0pt,outer sep=0pt,anchor=base,text=tgInk,font=\tgFont{10}},
    dataset/.style={font=\tgFont{11}\bfseries},
    tick/.style={font=\tgFont{9.3},text=tgTick},
    score/.style={anchor=base east,font=\tgFont{10.15}}]
\path[use as bounding box] (0,0) rectangle (845,429);
\def\tgLabelX{266.56}
\node[anchor=base east] at (\tgLabelX,26) {Joint success rate (\%)};
\node[anchor=base east,text=tgJadeT] (tgLegend) at (\tgLabelX,65) {\textbf{WSP4Rec}};
\draw[tgJadeT,line width=1.4bp,dash pattern=on 4bp off 2bp] (tgLegend.base west) ++(-51,-8) -- ++(41,0);
\foreach \xx/\dataset/\wins in {281/MIND-large/\tgMind,564/KuaiRec/\tgKuai}{
    \node[dataset] at ({\xx+125},27) {\dataset};
    \pgfmathsetmacro{\refx}{\xx+201*\wins/9}
    \fill[tgPill,rounded corners=4.4bp] ({\refx-43},39) rectangle ({\refx+43},73);
    \node[dataset,text=tgJadeT] at (\refx,65) {\tgRate{\wins}};
    \draw[tgAxis,line width=.68bp] (\xx,78)--(\xx,391);
    \foreach \t in {0,50,100}{
        \pgfmathsetmacro{\tickx}{\xx+2.01*\t}
        \ifnum\t>0\relax\draw[tgGrid,line width=.52bp] (\tickx,78)--(\tickx,391);\fi
        \node[tick] at (\tickx,417) {\t};}
    \draw[tgJadeR,line width=1.2bp,dash pattern=on 3.2bp off 2bp] (\refx,74)--(\refx,362);}
\foreach \yy/\method/\mind/\kuai/\pal in {
     94/Full-FT/1/3/tgBlue,
    127/Head-FT/3/3/tgBlue,
    160/LoRA-FT/0/3/tgBlue,
    193/Logit-Anchored FT/1/3/tgBlue,
    226/Objective-Aware FT/6/3/tgBlue,
    270/Fixed Terminal/3/2/tgGray,
    303/Deterministic Multi-Layer/5/0/tgGray,
    342/\textcolor{tgLilacT}{Unguided WSP}/3/7/tgLilac,
    375/\textcolor{tgJadeT}{\textbf{WSP4Rec}}/\tgMind/\tgKuai/tgJade}{
    \node[anchor=base east] at (\tgLabelX,{\yy+7.8}) {\method};
    \foreach \xx/\wins/\best in {281/\mind/6,564/\kuai/7}{
        \ifnum\wins>0\relax
            \pgfmathsetmacro{\barwidth}{201*\wins/9}
            \shade[left color=\pal L,right color=\pal R]
                (\xx,{\yy-10.5}) [rounded corners=1.48bp] -- ++(\barwidth,0)
                -- ++(0,21) [sharp corners] -- ++(-\barwidth,0) -- cycle;
        \fi
        \node[score,text=\pal T] at ({\xx+263},{\yy+7.8})
            {\ifnum\wins<\best\relax\else\bfseries\fi\tgRate{\wins}};}}
\draw[tgRule,line width=.48bp] (5,248)--(832,248);
\end{tikzpicture}%
}%
\endgroup
    \end{minipage}%
    }
    \caption{Generalization of WSP4Rec from discriminative to generative recommendation on TIGER.}
    \label{fig:tiger}
    \Description{WSP4Rec has the highest joint success rate on TIGER for both datasets, reaching 77.8 percent on MIND-large and 88.9 percent on KuaiRec.}
\end{figure}

Fig.~\ref{fig:tiger} evaluates whether WSP4Rec generalizes beyond discriminative recommenders to generative recommenders like TIGER~\citep{rajput2023recommender}. Despite this fundamental difference in scoring mechanisms, WSP4Rec achieves the highest JSR on both datasets, reaching \textbf{77.8\% on MIND-large and 88.9\% on KuaiRec}. The improvement is particularly pronounced on MIND-large, where WSP4Rec more than doubles the JSR of Unguided WSP. These results demonstrate that our reasoning principles generalize across distinct recommendation paradigms, enabling effective behavioral control in both discriminative and generative architectures.

\subsection{Composability of WSP4Rec}
\label{sec:composition}
\begin{table}[t]
    \centering
    \caption{Multi-objective control through additive composition of weight updates on MIND-large.}
    \label{tab:composability}
    \small
    \setlength{\tabcolsep}{3.3pt}
    \renewcommand{\arraystretch}{1.04}
    \scalebox{1.00}{%
    \resizebox{\linewidth}{!}{%
    \begin{tabular}{@{}lccccc@{}}
        \toprule
        \multirow{2}{*}{Method}
        & \multicolumn{5}{c}{Composition JSR (\%) $\uparrow$} \\
        \cmidrule(l){2-6}
        & ST+PD & ST+RI & PD+RI & ST+PD+RI & Avg. \\
        \midrule
        Fixed Terminal
        & 40.0 & 13.3 & 0.0 & 0.0 & 13.3 \\
        Unguided WSP
        & 46.7 & 66.7 & 40.0 & 20.0 & 43.3 \\
        \makebox[9.389em][l]{WSP4Rec w/o PGC}
        & 53.3 & 66.7 & 40.0 & 26.7 & 46.7 \\
        \midrule
        \textbf{WSP4Rec}
        & \textbf{66.7} & \textbf{80.0} & \textbf{46.7}
        & \textbf{40.0} & \textbf{58.3} \\
        \bottomrule
    \end{tabular}%
    }%
    }
\end{table}

Recommendation platforms often pursue multiple objectives simultaneously. We therefore investigate whether WSP4Rec can achieve multi-objective control by reusing independently programmed weight updates. Given a set of objectives $\mathcal{S}$, we directly compose their corresponding updates as $\theta_{\mathcal{S}} = \theta + \sum_{i\in\mathcal{S}}\Delta\theta_i$ without additional training, joint reasoning, or coefficient tuning.

We evaluate all pairwise and three-way combinations of ST, PD, and RI (Tab.~\ref{tab:task_protocol}) on MIND-large, yielding 60 tasks across five discriminative architectures and three random seeds.  
Tab.~\ref{tab:composability} shows that WSP4Rec consistently outperforms all baselines across the four objective combinations, improving overall composition JSR from 43.3\% to 58.3\% over Unguided WSP. Notably, WSP4Rec \textbf{doubles the JSR under three-way composition}, from 20.0\% to 40.0\%. These results highlight the potential of independently programmed weight updates as reusable building blocks for adapting recommender systems to evolving platform objectives.

\subsection{WSP4Rec vs. Scoring Rules}
\label{sec:posthoc}

\textit{Why edit model weights when simple scoring rules can already steer recommendation behavior?} To answer this question, we conduct two experiments on MIND-large. At the ranking stage, WSP4Rec more reliably achieves behavioral targets while preserving personalization. At the retrieval stage, it extends control beyond the original candidate pool without additional rule-based scoring at inference time.

\begin{figure*}[t]
    \centering
    \scalebox{1.00}{%
    \parbox{0.96\linewidth}{%
\begingroup
\definecolor{cpInk}{HTML}{16273D}
\definecolor{cpNavy}{HTML}{2C465F}
\definecolor{cpSteel}{HTML}{435B70}
\definecolor{cpLine}{HTML}{CBD7DE}
\definecolor{cpFaint}{HTML}{F4F7F9}
\definecolor{cpPale}{HTML}{EBEFF9}
\definecolor{cpMint}{HTML}{E3F4ED}
\definecolor{cpPeach}{HTML}{FBEDE6}
\definecolor{cpA}{HTML}{00795A}
\definecolor{cpB}{HTML}{475C99}
\definecolor{cpPine}{HTML}{276453}
\definecolor{cpRust}{HTML}{A14E33}
\definecolor{cpCopper}{HTML}{8D503B}
\definecolor{cpGray}{HTML}{7E93A0}
\newcommand{\cpFont}[1]{\fontfamily{ptm}\fontsize{#1bp}{11bp}\selectfont}
\resizebox{\linewidth}{!}{%
\begin{tikzpicture}[x=1bp,y=-1bp,inner sep=0pt,outer sep=0pt,line cap=round,line join=round,
    every node/.style={text=cpInk,font=\cpFont{8.5}},
    cpTitle/.style={anchor=base west,text=cpNavy,font=\cpFont{10.4}\bfseries},
    cpEdge/.style={->,>=latex,line width=0.95bp},
    cpDot/.style={circle,fill=white,draw=cpNavy,line width=0.72bp,minimum size=14.6bp},
    cpSign/.style={circle,fill=white,line width=0.62bp,minimum size=9bp,font=\cpFont{8.6}\bfseries}]
\path[use as bounding box] (0,0) rectangle (486,259.85);
\node[cpTitle] at (3,10.2) {(a)\enspace Popularity debiasing};
\draw[cpLine,line width=.55bp] (123,7.1) -- (483,7.1);
\newcommand{\cpChevron}[2]{%
  \begin{scope}[shift={(#1,#2)}]
     \fill[cpGray] (-3.25,-5.8) -- (2.55,0) -- (-3.25,5.8) -- (-3.25,2.34) -- (-.88,0) -- (-3.25,-2.34) -- cycle;
  \end{scope}%
}
\newcommand{\cpNetwork}[9]{%
  \begin{scope}[shift={(#1,0)}]
    \fill[#2,rounded corners=1.4bp] (0,16) rectangle (152,31.6);
    \node[text=white,font=\cpFont{9.7}\bfseries] at (76,23.8) {#3};
    \foreach \xpos/\lname in {34/Hidden layer 1,95/Hidden layer 2,139/Score}{
      \node[anchor=base,text=cpSteel,font=\cpFont{7.7}\itshape] at (\xpos,43.4) {\lname};
    }
    \draw[cpLine,line width=.53bp] (10.1,46.45) -- (58.1,46.45) (72,46.45) -- (118,46.45) (129,46.45) -- (149,46.45);
    \begin{scope}[shift={(0,13.3)}]
    \node[cpDot] at (34,46.55) {{\fontsize{9pt}{11pt}\selectfont $h_{28}$}};
    \draw[draw=cpLine,fill=cpFaint,line width=.55bp,rounded corners=3bp] (8,63.45) rectangle (60,82.65);
    \foreach \xx/\idx in {17/6,34/10,51/11}{\node[cpDot] at (\xx,73.05) {{\fontsize{9pt}{11pt}\selectfont $h_{\idx}$}};}
    \foreach \yy/\idx in {46.55/19,73.05/31}{\node[cpDot,fill=#5,draw=#4,minimum size=16.5bp,text=#4] at (95,\yy) {{\fontsize{9pt}{11pt}\selectfont $z_{\idx}$}};}
    \draw[cpEdge,#4] (42.2,46.55) -- (85.9,46.55) node[midway,cpSign,draw=#4,text=#4] {{\fontsize{8pt}{11pt}\selectfont $#6$}};
    \draw[cpEdge,#4] (61,73.05) -- (85.9,73.05) node[midway,cpSign,draw=#4,text=#4] {{\fontsize{8pt}{11pt}\selectfont $#6$}};
    \ifnum#7=1
      \draw[cpEdge,#4] (54.3,62.65) -- (87.05,51) node[midway,cpSign,draw=#4,text=#4] {{\fontsize{8pt}{11pt}\selectfont $#6$}};
    \fi
    \draw[cpEdge,cpNavy] (104.25,48.6) -- (132,55.87);
    \draw[cpEdge,cpNavy] (104.25,71) -- (132,62.83);
    \foreach \yy in {46,73.3}{\node[text=cpNavy] at (118,\yy) {{\fontsize{9pt}{11pt}\selectfont $-1$}};}
    \node[cpDot,minimum size=16.4bp,font=\cpFont{10.5}] at (140,59.35) {{\fontsize{10pt}{11pt}\selectfont $s$}};
    \node[anchor=base] at (76,94.56) {#8};
    \node[anchor=base] at (76,104.86) {#9};
    \end{scope}
  \end{scope}%
}
\cpNetwork{3}{cpNavy}{1\enspace PGP proposal}{cpNavy}{cpFaint}{-}{1}
  {The two ReLUs should reduce the}{penalty as popularity falls.}
\cpNetwork{167}{cpCopper}{2\enspace PGC review}{cpRust}{cpPeach}{+}{1}
  {Stored input weights are positive. Both}{units penalize the less popular item more.}
\cpNetwork{331}{cpPine}{3\enspace PGC redesign}{cpA}{cpMint}{-}{0}
  {The edit splits the inputs, restores}{negative weights and lowers both biases.}
\cpChevron{161}{72.65}\cpChevron{325}{72.65}
\draw[cpNavy,line width=.68bp] (3,125.8) -- (483,125.8);
\newcommand{\cpBall}[3]{%
  \begin{scope}[shift={(#1,#2)},scale=#3,rotate=31]
    \draw[fill=cpA!24,draw=cpPine,line width=.74bp] (-12,0) .. controls (-7,-8.6) and (7,-8.6) .. (12,0) .. controls (7,8.6) and (-7,8.6) .. cycle;
    \draw[cpPine,line width=.68bp] (-12,0) .. controls (-6,-2.8) and (6,-2.8) .. (12,0);
    \foreach \d in {-1,1}{\draw[white,line width=1.2bp] (8*\d,-3.45) .. controls (6.6*\d,-1.5) and (6.6*\d,1.5) .. (8*\d,3.45);}
    \foreach \d in {-3,-1,1,3}{\draw[cpPine,line width=.62bp] (\d,-.32) -- (\d,-3.35);}
  \end{scope}%
}
\newcommand{\cpGavel}[3]{%
  \begin{scope}[shift={(#1,#2)},scale=#3,draw=cpB,fill=cpB!24,line width=.7bp]
    \draw[fill=cpB!24,rounded corners=.65bp] (-10,8) rectangle (7,5.55);
    \draw (-11.55,8) -- (9,8);
    \begin{scope}[shift={(-1,-2)},rotate=-33]
      \draw[fill=cpB!24,rounded corners=.6bp] (-4,-1) rectangle (11,1);
      \draw[fill=cpB!24] (-6,-5) rectangle (0,5);
      \foreach \y in {-5.85,4.15}{\draw[fill=cpB!24,rounded corners=.5bp] (-7.2,\y) rectangle (1.25,\y+1.7);}
      \draw[white] (-4.8,-2.87) -- (-4.8,2.94);
    \end{scope}
  \end{scope}%
}
\node[cpTitle] at (3,140.16) {(b)\enspace A MIND-large example};
\node[anchor=base west,font=\cpFont{8.68}] at (3,151.87) {The MLP inputs for A and B differ only in prior click count.};
\newcommand{\cpExample}[7]{%
  \begin{scope}[shift={(#1,0)}]
    \fill[#2,rounded corners=2.4bp] (0,129.8) rectangle (121,156.6);
    #3{15.8}{143.32}{1.025}
    \node[circle,fill=#4,minimum size=10.7bp,text=white,font=\cpFont{7}\bfseries] at (36,137.82) {#5};
    \node[anchor=base west,text=#4,font=\cpFont{9.14}\bfseries] at (44.4,140.48) {#6};
    \node[anchor=base west,font=\cpFont{8.28}] at (31.2,151.9) {#7 prior clicks};
  \end{scope}%
}
\cpExample{237}{cpMint}{\cpBall}{cpA}{A}{NFL opinion}{3}
\cpExample{361.7}{cpPale}{\cpGavel}{cpB}{B}{Court report}{486}
\node[anchor=base east,text=cpA,font=\cpFont{7.98}\bfseries\itshape] at (352.1,151.9) {Clicked};
\node[anchor=base east,text=cpB,font=\cpFont{7.98}\bfseries\itshape] at (476.8,151.9) {Skipped};
\begin{scope}[shift={(0,18.1)}]
\newcommand{\cpCard}[2]{%
  \begin{scope}[shift={(#1,180.9)}]
    \ifnum#2<3
      \ifnum#2=1 \def\cpColor{cpA}\def\cpBackground{cpMint}\def\cpLetter{A}%
      \else \def\cpColor{cpB}\def\cpBackground{cpPale}\def\cpLetter{B}\fi
      \draw[fill=\cpBackground,draw=\cpColor,line width=.68bp,rounded corners=1.5bp] (-11.37,-13.55) rectangle (11.37,13.55);
      \ifnum#2=1 \cpBall{0}{-3}{.72}\else \cpGavel{0}{-3}{.72}\fi
      \fill[\cpColor,rounded corners=1bp] (-11.34,4.15) rectangle (11.34,13.53);
      \node[anchor=base,text=white,font=\cpFont{8.35}\bfseries] at (0,11.55) {\cpLetter};
    \else
      \draw[fill=cpFaint,draw=cpLine,line width=.45bp,rounded corners=1.5bp] (-11.37,-13.55) rectangle (11.37,13.55);
      \fill[cpLine] (-7.7,-9.4) rectangle (-.77,-3);
      \foreach \y in {-8.7,-6.05,-3.5}{\draw[cpLine,line width=.97bp] (1.8,\y) -- (7.7,\y);}
      \foreach \y/\edge in {0/7.7,2.73/7.7,5.46/3}{\draw[cpLine,line width=.84bp] (-7.7,\y) -- (\edge,\y);}
      \node[anchor=base,text=cpGray,font=\cpFont{7.25}\bfseries] at (0,11.45) {\ifcase#2\or A\or B\or C\or D\or E\or F\fi};
    \fi
  \end{scope}%
}
\newcommand{\cpRank}[8]{%
  \begin{scope}[shift={(#1,0)}]
    \draw[cpLine,line width=.55bp] (0,143.4) -- (152,143.4);
    \node[anchor=base,text=#2,font=\cpFont{9.6}\bfseries] at (76,154.28) {#4};
    \foreach \id [count=\rank] in {#5}{%
        \pgfmathsetmacro{\pos}{12.41+(\rank-1)*25.435}
        \node[anchor=base,text=cpSteel,font=\cpFont{8}] at (\pos,163.15) {\rank};
        \cpCard{\pos}{\id}
    }
    \node[anchor=base,text=cpSteel] at (76,206.32) {Penalty on A / B\quad #6};
    \node[anchor=base,text=#2,font=\cpFont{9}\bfseries] at (76,218.30) {Logit gap\quad {\fontsize{9pt}{11pt}\selectfont $s(\mathrm{A})-s(\mathrm{B})=#7$}};
    \fill[#3,rounded corners=1.65bp] (0,224.35) rectangle (152,239.27);
    \node[anchor=base,text=#2,font=\cpFont{8.55}\bfseries] at (76,234.76) {#8};
  \end{scope}%
}
\cpRank{3}{cpNavy}{cpFaint}{Original MLP}{2,1,3,4,5,6}{0.000\, /\, 0.000}{-0.159}{Target win-rate gain {\fontsize{9pt}{11pt}\selectfont $\geq +3.00$} pp}
\cpRank{167}{cpRust}{cpPeach}{After PGP}{2,3,4,1,6,5}{2.924\, /\, 1.941}{-1.143}{Test win-rate gain {\fontsize{9pt}{11pt}\selectfont $-28.50$} pp}
\cpRank{331}{cpA}{cpMint}{After PGC}{1,2,4,3,5,6}{0.000\, /\, 0.401}{+0.242}{Test win-rate gain {\fontsize{9pt}{11pt}\selectfont $+15.84$} pp}
\cpChevron{161}{181.1}\cpChevron{325}{181.1}
\end{scope}
\end{tikzpicture}%
}%
\endgroup%
    }%
    }
    \caption{A case study of popularity debiasing with WSP4Rec on MIND-large. (a) The PGC identifies a sign error in the PGP's initial MLP edit. (b) The revised edit promotes the less popular, clicked article from fourth to first.}
    \label{fig:case_popularity}
    \Description{A sign error makes two hidden units penalize less popular articles. After the critic revises the update, the clicked article moves from fourth place to first.}
\end{figure*}
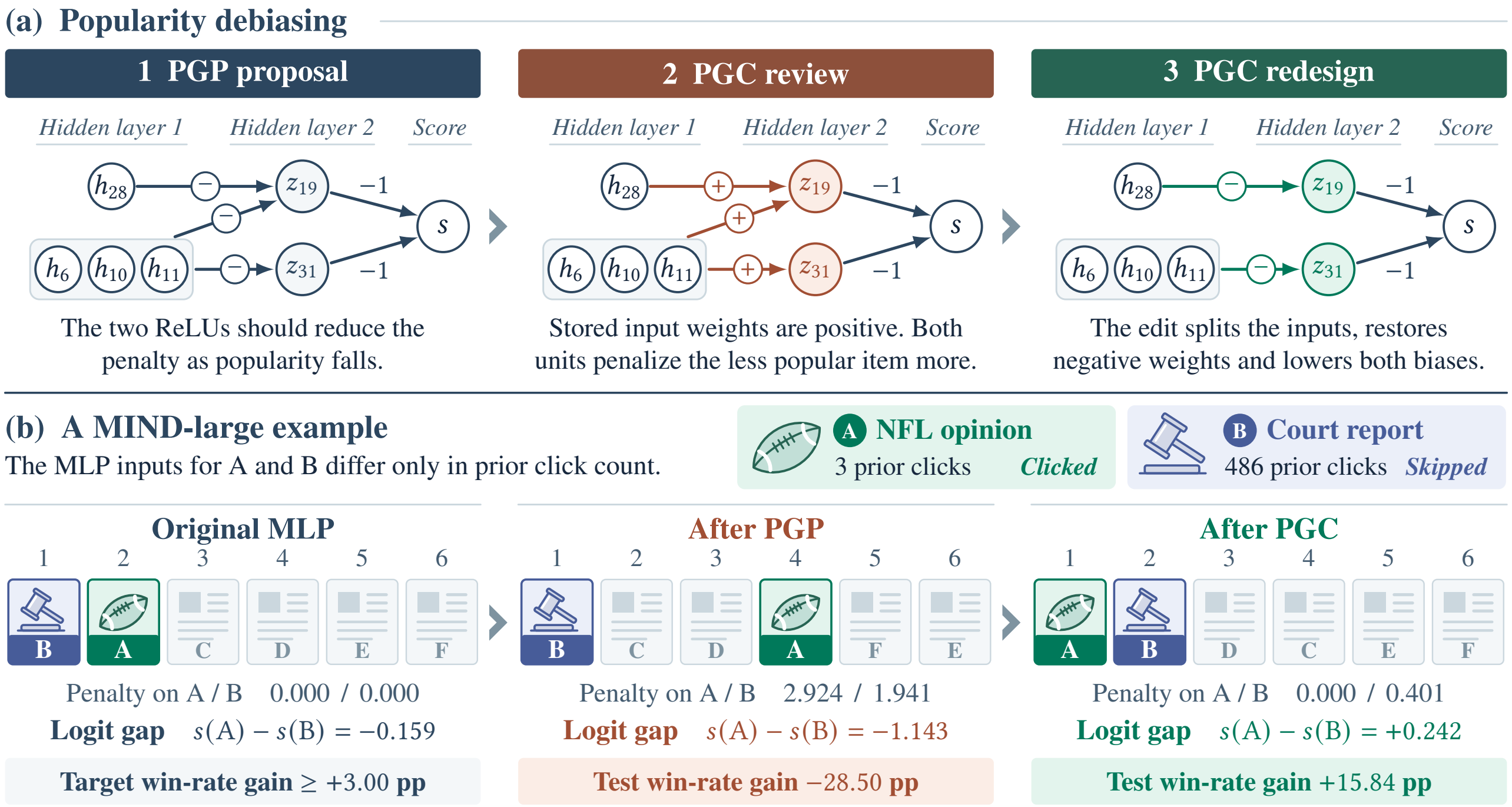

\subsubsection{Ranking-Stage Comparison}
\begin{table}[t]
    \centering
    \caption{Ranking-stage comparison of WSP4Rec and scoring rules on MIND-large.}
    \label{tab:posthoc}
    \scalebox{1.00}{%
    \begin{minipage}{0.66\linewidth}
        \centering
        \renewcommand{\arraystretch}{1.15}
        \resizebox{\linewidth}{!}{%
        \begin{tabular}{@{}lccc@{}}
            \toprule
            Method & Hit$\uparrow$ & $\Delta\mathrm{AUC}\uparrow$ & JSR$\uparrow$ \\
            \midrule
            Linear Bias
            & \textbf{100.0} & $-5.14$ & 60.0 \\
            Bounded Tanh
            & 73.3 & $\mathbf{-0.71}$ & 66.7 \\
            \midrule
            \textbf{WSP4Rec}
            & 97.8 & $\mathbf{-1.06}$ & \textbf{93.3} \\
            \bottomrule
        \end{tabular}%
        }
        \par\vspace{2pt}
        \raggedright
        \scriptsize
        \textit{Note.} $\Delta\mathrm{AUC}$ is scaled by $10^3$.
    \end{minipage}%
    }
\end{table}

We compare WSP4Rec with two scoring rules~\citep{abdollahpouri2019managing} on identical candidate sets. Linear Bias adjusts scores linearly with the target attribute, while Bounded Tanh bounds the adjustment. Both rules use preset coefficients without validation tuning. Details are provided in Appendix~\ref{app:posthoc}.

Tab.~\ref{tab:posthoc} reveals a trade-off between behavioral control and personalization under scoring rules. Linear Bias achieves every target but incurs the largest AUC drop. Bounded Tanh better preserves AUC, yet reduces the target hit rate to 73.3\%. WSP4Rec achieves a 97.8\% hit rate with a comparable AUC drop to Bounded Tanh, yielding a \textbf{93.3\% JSR} compared with 66.7\% for the strongest scoring rule.

\begin{table}[t]
    \centering
    \caption{Retrieval-stage comparison of WSP4Rec and scoring rules on MIND-large. Beyond@20 measures the fraction of top-10 articles outside the original top 20. Rule Scope denotes the number of articles rescored per request.}
    \label{tab:full_catalog}
    \small
    \setlength{\tabcolsep}{2pt}
    \renewcommand{\arraystretch}{1.12}
    \scalebox{1.00}{%
    \resizebox{0.9\linewidth}{!}{%
    \begin{tabular}{@{}lccrrrr@{}}
        \toprule
        \multirow{2}{*}{Method} & \multirow{2}{*}{Val.} & \multirow{2}{*}{Rule Scope}
        & \multicolumn{4}{c}{Beyond@20 (\%)} \\
        \cmidrule(lr){4-7}
        & & & ST & PD & RI & Avg. \\
        \midrule
        Re-rank@20 & $\checkmark$ & 20 & 0.00 & 0.00 & 0.00 & 0.00 \\
        Re-rank@50 & $\checkmark$ & 50 & 12.87 & 0.17 & 5.13 & 6.06 \\
        Re-rank@100 & $\checkmark$ & 100 & 14.07 & 0.17 & 7.48 & 7.24 \\
        Full-Catalog Bias & $\checkmark$ & 130,378 & 14.32 & 0.17 & 12.58 & 9.02 \\
        \midrule
        \textbf{WSP4Rec} & $\times$ & 0 & \textbf{15.36} & \textbf{8.20} & \textbf{18.45} & \textbf{14.00} \\
        \bottomrule
    \end{tabular}%
    }%
    }
\end{table}
\subsubsection{Retrieval-Stage Comparison}

Re-ranking rules are inherently limited to the retrieved candidates. To examine whether weight-space programming can overcome this limitation, we evaluate Two-Tower~\citep{yi2019sampling} on 8,192 held-out impressions. Re-rank@$M$ applies a validation-tuned scoring rule to the original top $M$ articles, while Full-Catalog Bias extends it to the entire catalog.

As shown in Tab.~\ref{tab:full_catalog}, expanding the scoring scope from 20 to 100 articles increases average Beyond@20 from 0.00\% to 7.24\%. Even scoring all 130,378 articles yields only 9.02\%. WSP4Rec achieves \textbf{14.00\%}, outperforming these tuned rules across all three objectives without validation tuning or additional rule-based scoring at inference time. Detailed results are provided in Appendix~\ref{app:retrieval_results}.

\subsection{Case Study}
\label{sec:case_study}

Fig.~\ref{fig:case_popularity} illustrates the gap between editability and controllability through a popularity debiasing task on MIND-large. Although the initial edit aims to mitigate popularity bias, a sign error causes two hidden units to penalize less popular items more heavily. The PGC identifies this discrepancy and autonomously redesigns the edit without data or forward passes. As a result, the clicked article with only three prior clicks moves from fourth to first. Across the test set, the target win-rate gain shifts from $-28.50$ to $\mathbf{+15.84}$ percentage points while both performance constraints are satisfied.

\section{Conclusion}
\label{sec:conclusion}

In this work, we systematically investigate weight-space programming for recommender systems and reveal a fundamental gap between editability and controllability. To bridge this gap, we derive four Weight-Space Reasoning Principles from the inherent sparse--dense coupling of recommender models and introduce \textbf{WSP4Rec}, a theory-guided framework for controllable weight-space programming. Extensive experiments across six heterogeneous architectures demonstrate its effectiveness, generalizability, and composability under zero-data and zero-forward constraints. Our findings highlight the potential of weight-space programming to decouple model adaptation from feedback acquisition, enabling recommender systems to respond to rapidly evolving platform objectives while preserving personalization.


\section*{Impact Statement}
Weight-space programming offers a new mechanism for adapting recommender systems to changing objectives without waiting for additional feedback. This capability could support timely corrections to undesirable recommendation patterns and broaden opportunities for underexposed content. Meanwhile, directly editing recommender weights may affect exposure distributions across large user populations. Our emphasis on controllability and personalization preservation is a step toward mitigating unintended effects. Further consideration of fairness and long-term ecosystem impacts remains important for real-world deployment.

\section*{AI Disclosure Statement}
Large language models are an integral part of our research methodology. They are used to interpret recommender weights, generate model-specific weight updates as the PGP, and assess and refine them as the PGC. The resulting edits are evaluated on held-out data using predefined behavioral targets and recommendation performance constraints. We also use generative AI tools to correct grammatical and typo errors and improve the clarity and readability of the manuscript. The authors take full responsibility for the final content of this paper.


\bibliographystyle{ACM-Reference-Format}
\bibliography{reference}


\begin{thebibliography}{34}


\ifx \showCODEN    \undefined \def \showCODEN     #1{\unskip}     \fi
\ifx \showDOI      \undefined \def \showDOI       #1{#1}\fi
\ifx \showISBNx    \undefined \def \showISBNx     #1{\unskip}     \fi
\ifx \showISBNxiii \undefined \def \showISBNxiii  #1{\unskip}     \fi
\ifx \showISSN     \undefined \def \showISSN      #1{\unskip}     \fi
\ifx \showLCCN     \undefined \def \showLCCN      #1{\unskip}     \fi
\ifx \shownote     \undefined \def \shownote      #1{#1}          \fi
\ifx \showarticletitle \undefined \def \showarticletitle #1{#1}   \fi
\ifx \showURL      \undefined \def \showURL       {\relax}        \fi
\providecommand\bibfield[2]{#2}
\providecommand\bibinfo[2]{#2}
\providecommand\natexlab[1]{#1}
\providecommand\showeprint[2][]{arXiv:#2}

\bibitem[Abdollahpouri et~al\mbox{.}(2019)]%
        {abdollahpouri2019managing}
\bibfield{author}{\bibinfo{person}{Himan Abdollahpouri}, \bibinfo{person}{Robin
  Burke}, {and} \bibinfo{person}{Bamshad Mobasher}.}
  \bibinfo{year}{2019}\natexlab{}.
\newblock \showarticletitle{Managing popularity bias in recommender systems
  with personalized re-ranking}.
\newblock \bibinfo{journal}{\emph{arXiv preprint arXiv:1901.07555}}
  (\bibinfo{year}{2019}).
\newblock


\bibitem[Ahmed(2026)]%
        {ahmed2026can}
\bibfield{author}{\bibinfo{person}{Nazmus~Sakib Ahmed}.}
  \bibinfo{year}{2026}\natexlab{}.
\newblock \showarticletitle{Can an LLM Actually Reason and Program about Neural
  Network's Weights or is it just memorization on steroids? Exploring"
  Weight-Space Programming"}.
\newblock \bibinfo{journal}{\emph{arXiv preprint arXiv:2611.08070}}
  (\bibinfo{year}{2026}).
\newblock


\bibitem[Ba and Caruana(2014)]%
        {ba2014deep}
\bibfield{author}{\bibinfo{person}{Lei~J Ba} {and} \bibinfo{person}{Rich
  Caruana}.} \bibinfo{year}{2014}\natexlab{}.
\newblock \showarticletitle{Do deep nets really need to be deep?}
\newblock \bibinfo{journal}{\emph{Advances in neural information processing
  systems}}  \bibinfo{volume}{27} (\bibinfo{year}{2014}).
\newblock


\bibitem[Burges et~al\mbox{.}(2005)]%
        {burges2005learning}
\bibfield{author}{\bibinfo{person}{Chris Burges}, \bibinfo{person}{Tal Shaked},
  \bibinfo{person}{Erin Renshaw}, \bibinfo{person}{Ari Lazier},
  \bibinfo{person}{Matt Deeds}, \bibinfo{person}{Nicole Hamilton}, {and}
  \bibinfo{person}{Greg Hullender}.} \bibinfo{year}{2005}\natexlab{}.
\newblock \showarticletitle{Learning to rank using gradient descent}. In
  \bibinfo{booktitle}{\emph{Proceedings of the 22nd international conference on
  Machine learning}}. \bibinfo{pages}{89--96}.
\newblock


\bibitem[Chen et~al\mbox{.}(2023)]%
        {chen2023controllable}
\bibfield{author}{\bibinfo{person}{Sirui Chen}, \bibinfo{person}{Yuan Wang},
  \bibinfo{person}{Zijing Wen}, \bibinfo{person}{Zhiyu Li},
  \bibinfo{person}{Changshuo Zhang}, \bibinfo{person}{Xiao Zhang},
  \bibinfo{person}{Quan Lin}, \bibinfo{person}{Cheng Zhu}, {and}
  \bibinfo{person}{Jun Xu}.} \bibinfo{year}{2023}\natexlab{}.
\newblock \showarticletitle{Controllable multi-objective re-ranking with policy
  hypernetworks}. In \bibinfo{booktitle}{\emph{Proceedings of the 29th ACM
  SIGKDD conference on knowledge discovery and data mining}}.
  \bibinfo{pages}{3855--3864}.
\newblock


\bibitem[Covington et~al\mbox{.}(2016)]%
        {covington2016deep}
\bibfield{author}{\bibinfo{person}{Paul Covington}, \bibinfo{person}{Jay
  Adams}, {and} \bibinfo{person}{Emre Sargin}.}
  \bibinfo{year}{2016}\natexlab{}.
\newblock \showarticletitle{Deep neural networks for youtube recommendations}.
  In \bibinfo{booktitle}{\emph{Proceedings of the 10th ACM conference on
  recommender systems}}. \bibinfo{pages}{191--198}.
\newblock


\bibitem[De~Cao et~al\mbox{.}(2021)]%
        {de2021editing}
\bibfield{author}{\bibinfo{person}{Nicola De~Cao}, \bibinfo{person}{Wilker
  Aziz}, {and} \bibinfo{person}{Ivan Titov}.} \bibinfo{year}{2021}\natexlab{}.
\newblock \showarticletitle{Editing factual knowledge in language models}. In
  \bibinfo{booktitle}{\emph{Proceedings of the 2021 conference on empirical
  methods in natural language processing}}. \bibinfo{pages}{6491--6506}.
\newblock


\bibitem[Deng et~al\mbox{.}(2025)]%
        {deng2025onerec}
\bibfield{author}{\bibinfo{person}{Jiaxin Deng}, \bibinfo{person}{Shiyao Wang},
  \bibinfo{person}{Kuo Cai}, \bibinfo{person}{Lejian Ren},
  \bibinfo{person}{Qigen Hu}, \bibinfo{person}{Weifeng Ding},
  \bibinfo{person}{Qiang Luo}, {and} \bibinfo{person}{Guorui Zhou}.}
  \bibinfo{year}{2025}\natexlab{}.
\newblock \showarticletitle{Onerec: Unifying retrieve and rank with generative
  recommender and iterative preference alignment}.
\newblock \bibinfo{journal}{\emph{arXiv preprint arXiv:2502.18965}}
  (\bibinfo{year}{2025}).
\newblock


\bibitem[Gao et~al\mbox{.}(2022)]%
        {gao2022kuairec}
\bibfield{author}{\bibinfo{person}{Chongming Gao}, \bibinfo{person}{Shijun Li},
  \bibinfo{person}{Wenqiang Lei}, \bibinfo{person}{Jiawei Chen},
  \bibinfo{person}{Biao Li}, \bibinfo{person}{Peng Jiang},
  \bibinfo{person}{Xiangnan He}, \bibinfo{person}{Jiaxin Mao}, {and}
  \bibinfo{person}{Tat-Seng Chua}.} \bibinfo{year}{2022}\natexlab{}.
\newblock \showarticletitle{KuaiRec: A fully-observed dataset and insights for
  evaluating recommender systems}. In \bibinfo{booktitle}{\emph{Proceedings of
  the 31st ACM International Conference on Information \& Knowledge
  Management}}. \bibinfo{pages}{540--550}.
\newblock


\bibitem[He et~al\mbox{.}(2017)]%
        {he2017neural}
\bibfield{author}{\bibinfo{person}{Xiangnan He}, \bibinfo{person}{Lizi Liao},
  \bibinfo{person}{Hanwang Zhang}, \bibinfo{person}{Liqiang Nie},
  \bibinfo{person}{Xia Hu}, {and} \bibinfo{person}{Tat-Seng Chua}.}
  \bibinfo{year}{2017}\natexlab{}.
\newblock \showarticletitle{Neural collaborative filtering}. In
  \bibinfo{booktitle}{\emph{Proceedings of the 26th international conference on
  world wide web}}. \bibinfo{pages}{173--182}.
\newblock


\bibitem[Hou et~al\mbox{.}(2026)]%
        {hou2026weight}
\bibfield{author}{\bibinfo{person}{Junpeng Hou}, \bibinfo{person}{Jiaxing Qu},
  \bibinfo{person}{Derek Cheng}, \bibinfo{person}{Jaewon Yang},
  \bibinfo{person}{Abhinav Naikawadi}, {and} \bibinfo{person}{Karthik
  Subbian}.} \bibinfo{year}{2026}\natexlab{}.
\newblock \showarticletitle{Weight Coding: Evolving Web-Scale Recommenders
  through Direct Weight Edits with LLM Agents}.
\newblock \bibinfo{journal}{\emph{arXiv preprint arXiv:2611.29613}}
  (\bibinfo{year}{2026}).
\newblock


\bibitem[Hu et~al\mbox{.}(2021)]%
        {hu2021lora}
\bibfield{author}{\bibinfo{person}{Edward~J Hu}, \bibinfo{person}{Yelong Shen},
  \bibinfo{person}{Phillip Wallis}, \bibinfo{person}{Zeyuan Allen-Zhu},
  \bibinfo{person}{Yuanzhi Li}, \bibinfo{person}{Shean Wang},
  \bibinfo{person}{Lu Wang}, {and} \bibinfo{person}{Weizhu Chen}.}
  \bibinfo{year}{2021}\natexlab{}.
\newblock \showarticletitle{Lora: Low-rank adaptation of large language
  models}.
\newblock \bibinfo{journal}{\emph{arXiv preprint arXiv:2106.09685}}
  (\bibinfo{year}{2021}).
\newblock


\bibitem[Hu et~al\mbox{.}(2026)]%
        {hu2026exploring}
\bibfield{author}{\bibinfo{person}{Junru Hu}, \bibinfo{person}{Cheng Tang},
  \bibinfo{person}{Wei Li}, \bibinfo{person}{Hongze Zhu},
  \bibinfo{person}{Chun-Mei Feng}, \bibinfo{person}{Qi Zhang},
  \bibinfo{person}{Yirong Chen}, {and} \bibinfo{person}{Ming Hu}.}
  \bibinfo{year}{2026}\natexlab{}.
\newblock \showarticletitle{Exploring weight-space programming: Capabilities,
  generalization, and limitations}.
\newblock \bibinfo{journal}{\emph{arXiv preprint arXiv:2611.09382}}
  (\bibinfo{year}{2026}).
\newblock


\bibitem[Huang et~al\mbox{.}(2026)]%
        {huang2026weightrec}
\bibfield{author}{\bibinfo{person}{Xu Huang}, \bibinfo{person}{Jiawei Feng},
  \bibinfo{person}{Hongzheng Qin}, {and} \bibinfo{person}{Jiancan Wu}.}
  \bibinfo{year}{2026}\natexlab{}.
\newblock \showarticletitle{WeightRec: Evolving Sequential Recommenders with
  LLM-Guided Weight Edits}.
\newblock \bibinfo{journal}{\emph{arXiv preprint arXiv:2611.36398}}
  (\bibinfo{year}{2026}).
\newblock


\bibitem[Ilharco et~al\mbox{.}(2022)]%
        {ilharco2022editing}
\bibfield{author}{\bibinfo{person}{Gabriel Ilharco},
  \bibinfo{person}{Marco~Tulio Ribeiro}, \bibinfo{person}{Mitchell Wortsman},
  \bibinfo{person}{Suchin Gururangan}, \bibinfo{person}{Ludwig Schmidt},
  \bibinfo{person}{Hannaneh Hajishirzi}, {and} \bibinfo{person}{Ali Farhadi}.}
  \bibinfo{year}{2022}\natexlab{}.
\newblock \showarticletitle{Editing models with task arithmetic}.
\newblock \bibinfo{journal}{\emph{arXiv preprint arXiv:2212.04089}}
  (\bibinfo{year}{2022}).
\newblock


\bibitem[Kumar et~al\mbox{.}(2022)]%
        {kumar2022fine}
\bibfield{author}{\bibinfo{person}{Ananya Kumar}, \bibinfo{person}{Aditi
  Raghunathan}, \bibinfo{person}{Robbie Jones}, \bibinfo{person}{Tengyu Ma},
  {and} \bibinfo{person}{Percy Liang}.} \bibinfo{year}{2022}\natexlab{}.
\newblock \showarticletitle{Fine-tuning can distort pretrained features and
  underperform out-of-distribution}.
\newblock \bibinfo{journal}{\emph{arXiv preprint arXiv:2202.10054}}
  (\bibinfo{year}{2022}).
\newblock


\bibitem[Lee et~al\mbox{.}(2026)]%
        {lee2026steergr}
\bibfield{author}{\bibinfo{person}{Sunkyung Lee}, \bibinfo{person}{Xiaokai
  Wei}, \bibinfo{person}{Da Long}, \bibinfo{person}{Hyunsik Jeon},
  \bibinfo{person}{Jiajun Wu}, \bibinfo{person}{Rithwik Seth},
  \bibinfo{person}{Jongwuk Lee}, \bibinfo{person}{Michelle Gong}, {and}
  \bibinfo{person}{Gungor Polatkan}.} \bibinfo{year}{2026}\natexlab{}.
\newblock \showarticletitle{SteerGR: Steering Generative Recommendation via
  Sparse Autoencoders for Controllable Game Discovery}.
\newblock \bibinfo{journal}{\emph{arXiv preprint arXiv:2611.08790}}
  (\bibinfo{year}{2026}).
\newblock


\bibitem[Li et~al\mbox{.}(2026)]%
        {li2026weightcode}
\bibfield{author}{\bibinfo{person}{Bo Li}, \bibinfo{person}{Taoyong Cui},
  \bibinfo{person}{Bob Zhang}, \bibinfo{person}{Mengran Li},
  \bibinfo{person}{Chengyang Zhang}, \bibinfo{person}{Yang Zhang},
  \bibinfo{person}{Pheng~Ann Heng}, \bibinfo{person}{Wanli Ouyang},
  \bibinfo{person}{Pengfei Li}, \bibinfo{person}{Luxia Zhang}, {et~al\mbox{.}}}
  \bibinfo{year}{2026}\natexlab{}.
\newblock \showarticletitle{WeightCode: Installing new capabilities into neural
  networks via weight-space programming}.
\newblock \bibinfo{journal}{\emph{arXiv preprint arXiv:2611.25476}}
  (\bibinfo{year}{2026}).
\newblock


\bibitem[Meng et~al\mbox{.}(2022a)]%
        {meng2022locating}
\bibfield{author}{\bibinfo{person}{Kevin Meng}, \bibinfo{person}{David Bau},
  \bibinfo{person}{Alex Andonian}, {and} \bibinfo{person}{Yonatan Belinkov}.}
  \bibinfo{year}{2022}\natexlab{a}.
\newblock \showarticletitle{Locating and editing factual associations in gpt}.
\newblock \bibinfo{journal}{\emph{Advances in neural information processing
  systems}}  \bibinfo{volume}{35} (\bibinfo{year}{2022}),
  \bibinfo{pages}{17359--17372}.
\newblock


\bibitem[Meng et~al\mbox{.}(2022b)]%
        {meng2022mass}
\bibfield{author}{\bibinfo{person}{Kevin Meng}, \bibinfo{person}{Arnab~Sen
  Sharma}, \bibinfo{person}{Alex Andonian}, \bibinfo{person}{Yonatan Belinkov},
  {and} \bibinfo{person}{David Bau}.} \bibinfo{year}{2022}\natexlab{b}.
\newblock \showarticletitle{Mass-editing memory in a transformer}.
\newblock \bibinfo{journal}{\emph{arXiv preprint arXiv:2210.07229}}
  (\bibinfo{year}{2022}).
\newblock


\bibitem[Mitchell et~al\mbox{.}(2021)]%
        {mitchell2021fast}
\bibfield{author}{\bibinfo{person}{Eric Mitchell}, \bibinfo{person}{Charles
  Lin}, \bibinfo{person}{Antoine Bosselut}, \bibinfo{person}{Chelsea Finn},
  {and} \bibinfo{person}{Christopher~D Manning}.}
  \bibinfo{year}{2021}\natexlab{}.
\newblock \showarticletitle{Fast model editing at scale}.
\newblock \bibinfo{journal}{\emph{arXiv preprint arXiv:2110.11309}}
  (\bibinfo{year}{2021}).
\newblock


\bibitem[Rajput et~al\mbox{.}(2023)]%
        {rajput2023recommender}
\bibfield{author}{\bibinfo{person}{Shashank Rajput}, \bibinfo{person}{Nikhil
  Mehta}, \bibinfo{person}{Anima Singh}, \bibinfo{person}{Raghunandan
  Hulikal~Keshavan}, \bibinfo{person}{Trung Vu}, \bibinfo{person}{Lukasz
  Heldt}, \bibinfo{person}{Lichan Hong}, \bibinfo{person}{Yi Tay},
  \bibinfo{person}{Vinh Tran}, \bibinfo{person}{Jonah Samost}, {et~al\mbox{.}}}
  \bibinfo{year}{2023}\natexlab{}.
\newblock \showarticletitle{Recommender systems with generative retrieval}.
\newblock \bibinfo{journal}{\emph{Advances in Neural Information Processing
  Systems}}  \bibinfo{volume}{36} (\bibinfo{year}{2023}),
  \bibinfo{pages}{10299--10315}.
\newblock


\bibitem[Sar~Shalom and Daftary(2025)]%
        {sar2025addressing}
\bibfield{author}{\bibinfo{person}{Oren Sar~Shalom} {and} \bibinfo{person}{Neil
  Daftary}.} \bibinfo{year}{2025}\natexlab{}.
\newblock \showarticletitle{Addressing Multiple Hypothesis Bias in CTR
  Prediction for Ad Selection}. In \bibinfo{booktitle}{\emph{Proceedings of the
  Nineteenth ACM Conference on Recommender Systems}}.
  \bibinfo{pages}{1132--1136}.
\newblock


\bibitem[Shen et~al\mbox{.}(2026)]%
        {shen2026genrecedit}
\bibfield{author}{\bibinfo{person}{Chenglei Shen}, \bibinfo{person}{Teng Shi},
  \bibinfo{person}{Weijie Yu}, \bibinfo{person}{Xiao Zhang}, {and}
  \bibinfo{person}{Jun Xu}.} \bibinfo{year}{2026}\natexlab{}.
\newblock \showarticletitle{GenRecEdit: Adapting Model Editing for Generative
  Recommendation with Cold-Start Items}.
\newblock \bibinfo{journal}{\emph{arXiv preprint arXiv:2603.14259}}
  (\bibinfo{year}{2026}).
\newblock


\bibitem[Shen et~al\mbox{.}(2025)]%
        {shen2025paragon}
\bibfield{author}{\bibinfo{person}{Chenglei Shen}, \bibinfo{person}{Jiahao
  Zhao}, \bibinfo{person}{Xiao Zhang}, \bibinfo{person}{Weijie Yu},
  \bibinfo{person}{Ming He}, {and} \bibinfo{person}{Jianping Fan}.}
  \bibinfo{year}{2025}\natexlab{}.
\newblock \showarticletitle{Paragon: Parameter Generation for Controllable
  Multi-Task Recommendation}. In \bibinfo{booktitle}{\emph{Proceedings of the
  Nineteenth ACM Conference on Recommender Systems}}.
  \bibinfo{pages}{370--380}.
\newblock


\bibitem[Singh and Joachims(2018)]%
        {singh2018fairness}
\bibfield{author}{\bibinfo{person}{Ashudeep Singh} {and}
  \bibinfo{person}{Thorsten Joachims}.} \bibinfo{year}{2018}\natexlab{}.
\newblock \showarticletitle{Fairness of exposure in rankings}. In
  \bibinfo{booktitle}{\emph{Proceedings of the 24th ACM SIGKDD international
  conference on knowledge discovery \& data mining}}.
  \bibinfo{pages}{2219--2228}.
\newblock


\bibitem[Takehi et~al\mbox{.}(2026)]%
        {takehi2026sparks}
\bibfield{author}{\bibinfo{person}{Rikiya Takehi}, \bibinfo{person}{Jayden
  Teoh}, \bibinfo{person}{Alex Zhang}, {and} \bibinfo{person}{Omar Khattab}.}
  \bibinfo{year}{2026}\natexlab{}.
\newblock \showarticletitle{Sparks of Weight-Space Programming: LLMs can
  natively read \& write neural network weights}.
\newblock \bibinfo{journal}{\emph{Blog post}}  \bibinfo{volume}{2}
  (\bibinfo{year}{2026}).
\newblock


\bibitem[Wang et~al\mbox{.}(2021)]%
        {wang2021dcn}
\bibfield{author}{\bibinfo{person}{Ruoxi Wang}, \bibinfo{person}{Rakesh
  Shivanna}, \bibinfo{person}{Derek Cheng}, \bibinfo{person}{Sagar Jain},
  \bibinfo{person}{Dong Lin}, \bibinfo{person}{Lichan Hong}, {and}
  \bibinfo{person}{Ed Chi}.} \bibinfo{year}{2021}\natexlab{}.
\newblock \showarticletitle{Dcn v2: Improved deep \& cross network and
  practical lessons for web-scale learning to rank systems}. In
  \bibinfo{booktitle}{\emph{Proceedings of the web conference 2021}}.
  \bibinfo{pages}{1785--1797}.
\newblock


\bibitem[Wu et~al\mbox{.}(2020)]%
        {wu2020mind}
\bibfield{author}{\bibinfo{person}{Fangzhao Wu}, \bibinfo{person}{Ying Qiao},
  \bibinfo{person}{Jiun-Hung Chen}, \bibinfo{person}{Chuhan Wu},
  \bibinfo{person}{Tao Qi}, \bibinfo{person}{Jianxun Lian},
  \bibinfo{person}{Danyang Liu}, \bibinfo{person}{Xing Xie},
  \bibinfo{person}{Jianfeng Gao}, \bibinfo{person}{Winnie Wu}, {et~al\mbox{.}}}
  \bibinfo{year}{2020}\natexlab{}.
\newblock \showarticletitle{Mind: A large-scale dataset for news
  recommendation}. In \bibinfo{booktitle}{\emph{Proceedings of the 58th annual
  meeting of the association for computational linguistics}}.
  \bibinfo{pages}{3597--3606}.
\newblock


\bibitem[Yang and Zhan(2022)]%
        {yang2022generalized}
\bibfield{author}{\bibinfo{person}{Jiaqi Yang} {and} \bibinfo{person}{De-Chuan
  Zhan}.} \bibinfo{year}{2022}\natexlab{}.
\newblock \showarticletitle{Generalized delayed feedback model with post-click
  information in recommender systems}.
\newblock \bibinfo{journal}{\emph{Advances in Neural Information Processing
  Systems}}  \bibinfo{volume}{35} (\bibinfo{year}{2022}),
  \bibinfo{pages}{26192--26203}.
\newblock


\bibitem[Yi et~al\mbox{.}(2019)]%
        {yi2019sampling}
\bibfield{author}{\bibinfo{person}{Xinyang Yi}, \bibinfo{person}{Ji Yang},
  \bibinfo{person}{Lichan Hong}, \bibinfo{person}{Derek~Zhiyuan Cheng},
  \bibinfo{person}{Lukasz Heldt}, \bibinfo{person}{Aditee Kumthekar},
  \bibinfo{person}{Zhe Zhao}, \bibinfo{person}{Li Wei}, {and}
  \bibinfo{person}{Ed Chi}.} \bibinfo{year}{2019}\natexlab{}.
\newblock \showarticletitle{Sampling-bias-corrected neural modeling for large
  corpus item recommendations}. In \bibinfo{booktitle}{\emph{Proceedings of the
  13th ACM conference on recommender systems}}. \bibinfo{pages}{269--277}.
\newblock


\bibitem[Zhang et~al\mbox{.}(2021)]%
        {zhang2021causal}
\bibfield{author}{\bibinfo{person}{Yang Zhang}, \bibinfo{person}{Fuli Feng},
  \bibinfo{person}{Xiangnan He}, \bibinfo{person}{Tianxin Wei},
  \bibinfo{person}{Chonggang Song}, \bibinfo{person}{Guohui Ling}, {and}
  \bibinfo{person}{Yongdong Zhang}.} \bibinfo{year}{2021}\natexlab{}.
\newblock \showarticletitle{Causal intervention for leveraging popularity bias
  in recommendation}. In \bibinfo{booktitle}{\emph{Proceedings of the 44th
  international ACM SIGIR conference on research and development in information
  retrieval}}. \bibinfo{pages}{11--20}.
\newblock


\bibitem[Zhou et~al\mbox{.}(2018)]%
        {zhou2018deep}
\bibfield{author}{\bibinfo{person}{Guorui Zhou}, \bibinfo{person}{Xiaoqiang
  Zhu}, \bibinfo{person}{Chenru Song}, \bibinfo{person}{Ying Fan},
  \bibinfo{person}{Han Zhu}, \bibinfo{person}{Xiao Ma},
  \bibinfo{person}{Yanghui Yan}, \bibinfo{person}{Junqi Jin},
  \bibinfo{person}{Han Li}, {and} \bibinfo{person}{Kun Gai}.}
  \bibinfo{year}{2018}\natexlab{}.
\newblock \showarticletitle{Deep interest network for click-through rate
  prediction}. In \bibinfo{booktitle}{\emph{Proceedings of the 24th ACM SIGKDD
  international conference on knowledge discovery \& data mining}}.
  \bibinfo{pages}{1059--1068}.
\newblock


\bibitem[Zhu et~al\mbox{.}(2025)]%
        {zhu2025rankmixer}
\bibfield{author}{\bibinfo{person}{Jie Zhu}, \bibinfo{person}{Zhifang Fan},
  \bibinfo{person}{Xiaoxie Zhu}, \bibinfo{person}{Yuchen Jiang},
  \bibinfo{person}{Hangyu Wang}, \bibinfo{person}{Xintian Han},
  \bibinfo{person}{Haoran Ding}, \bibinfo{person}{Xinmin Wang},
  \bibinfo{person}{Wenlin Zhao}, \bibinfo{person}{Zhen Gong}, {et~al\mbox{.}}}
  \bibinfo{year}{2025}\natexlab{}.
\newblock \showarticletitle{Rankmixer: Scaling up ranking models in industrial
  recommenders}. In \bibinfo{booktitle}{\emph{Proceedings of the 34th ACM
  International Conference on Information and Knowledge Management}}.
  \bibinfo{pages}{6309--6316}.
\newblock


\end{thebibliography}

\appendix
\onecolumn
\addtolength{\intextsep}{0pt minus 4pt}

\section{Proofs and Scope of the Weight-Space Reasoning Principles}
\label{app:principles}

Fix a checkpoint and an edit. We compare scores before and after the edit on the same inputs. Three pair distributions enter the analysis. Uniform catalog pairs describe variation across embedding rows, controlled pairs measure target gain, and positive--negative pairs measure AUC. The latter two follow the request weighting in Appendix~\ref{app:pairs}.

\subsection{Edit Localization}
\label{app:wsp-local}

\textbf{Attenuation under LayerNorm.}
Let $P=I-\mathbf 1\mathbf 1^\top/d$ center coordinates, $h=Pz$, and $\delta=P\Delta z$. Write $q(h)=(\|h\|^2/d+\varepsilon)^{1/2}$ for $\varepsilon>0$. Before the affine transform, LayerNorm gives
\begin{equation}
 N(h+\delta)=\rho\left(N(h)+\frac{\delta}{q(h)}\right),\qquad
 \rho=\frac{q(h)}{q(h+\delta)}=\left(1+\frac{2h^\top\delta+\|\delta\|^2}{\|h\|^2+d\varepsilon}\right)^{-1/2}.
 \label{eq:app-general-rho}
\end{equation}
Projecting onto $h\ne0$ gives $\rho(1+h^\top\delta/\|h\|^2)N(h)$. When $h^\top\delta=0$, the projection reduces to $\rho N(h)$ with $\rho$ as in Eq.~\eqref{eq:wsp-local}.

\textbf{Propagation to the score.} Orthogonality here concerns activations. For a fixed readout $a$, the score change is $(\rho-1)a^\top N(h)+\rho a^\top\delta/q(h)$. The first term rescales the existing signal, while the second transmits the edit. Their relative signs determine whether they reinforce or offset each other.

\textbf{Pooling and parallel paths.} For $z=\sum_j a_jz_j$, the centered shift is
\begin{equation}
 P\Delta z=\sum_j a_j P\Delta z_j+\sum_j\Delta a_j P(z_j+\Delta z_j).
\end{equation}
Under mean pooling, an edit to one of $L$ entries contributes $P\Delta z_j/L$. Changing attention weights also redistributes the existing signals. For fixed differentiable branches $s(z)=\sum_b s_b(z)$, their local responses add as $\Delta s=\sum_b\nabla_z s_b(z)^\top\Delta z+o(\|\Delta z\|)$.

\textbf{Effect of edit location.} A nonconstant polynomial score change grows without bound along an unbounded input path. By contrast, an affine head update on fixed features $y=\gamma\odot N(h)+\beta$ obeys
\begin{equation}
 |\Delta s|=|(P(\gamma\odot\Delta w))^\top N(h)+\Delta w^\top\beta+\Delta b|
 \leq \sqrt d\,\|P(\gamma\odot\Delta w)\|+|\Delta w^\top\beta+\Delta b|,
\end{equation}
since $PN(h)=N(h)$ and $\|N(h)\|\leq\sqrt d$. For $b_*=P(\gamma\odot\Delta w)\ne0$, one of $h=\pm t b_*$ approaches the bound as $t\to\infty$.

\subsection{Directional Decoupling}
\label{app:wsp-gram}

\begin{proof}[Proof of Proposition~\ref{prop:wsp-gram}]
For a fixed user, draw $I,J$ independently and uniformly from the $n$ valid items. Set $\tilde e_i=e_i-\bar e$ and $Z_i=\delta^\top\tilde e_i$. An item-independent offset cancels, so the updated margin is $M+Z_I-Z_J$. Independence and centering give
\begin{equation}
 \mathbb E[(Z_I-Z_J)^2]=2\mathbb E[Z_I^2]=2\delta^\top G\delta.
\end{equation}
A sign change, including a tie created or broken, requires $|M|\leq m$ or $|Z_I-Z_J|\geq m$ for any $m>0$. The union bound and Markov's inequality give Eq.~\eqref{eq:wsp-gram}.
\end{proof}

\textbf{Comparing directions.} In a dot-product retriever, shifting the user vector by $\delta$ induces precisely this margin change. For eigenpairs $(\lambda_k,q_k)$ of $G$, the catalog variance $\delta^\top G\delta=\sum_k\lambda_k(q_k^\top\delta)^2$ is available from the checkpoint. Among directions with similar target effects, avoiding high-variance axes unrelated to the target lowers the second term of the bound. Actual reversals also depend on which pairs have small margins.

\textbf{Exposure and nonlinear edits.} For any pair distribution, let $D=e_I-e_J$ and $H=\mathbb E[DD^\top]$. The second moment becomes $\delta^\top H\delta$. Independent draws with probabilities $w_i$ give $H=2\operatorname{Cov}_w(e_I)$, while uniform sampling without replacement gives $H=2nG/(n-1)$. If the margin shift is $\delta^\top D+R_{IJ}$, the triangle inequality gives, for $0<a<m$,
\begin{equation}
 \Pr(\text{order change})\leq\Pr(|M|\leq m)+\frac{\delta^\top H\delta}{(m-a)^2}+\Pr(|R_{IJ}|\geq a).
\end{equation}

\subsection{Magnitude Control}
\label{app:wsp-gain}

\textbf{Target gain.} Draw an eligible request uniformly, then draw a matched pair uniformly within it. Orient the pair $(a,b)$ so the instruction favors $a$. Let $M=s_\theta(u,a)-s_\theta(u,b)$ and $U=\Delta s(u,a)-\Delta s(u,b)$. With half credit for ties,
\begin{equation}
 W(m)=\mathbb I[m>0]+\tfrac12\mathbb I[m=0],\qquad
 p=\mathbb E[W(M)],\qquad \Delta B_{\mathcal I}=\mathbb E[W(M+U)-W(M)].
 \label{eq:app-win}
\end{equation}
Only pairs that cross or reach the decision boundary, or leave a tie, contribute to the gain. The same mean shift can therefore yield different gains across margin distributions.

\textbf{Derivation of Eq.~\eqref{eq:wsp-gain}.} Suppose $M$ and $M+U$ have Gaussian marginals with means $\mu$ and $\mu+\eta$ and positive standard deviations $\sigma_M$ and $\sigma_M'$, respectively. Then $p=\Phi(\mu/\sigma_M)$ and $p'=\Phi((\mu+\eta)/\sigma_M')$. For $0<p<p+\tau<1$, monotonicity gives
\begin{equation}
 p'\geq p+\tau\quad\Longleftrightarrow\quad
 \eta=\mathbb E[U]\geq\underbrace{\sigma_M'\Phi^{-1}(p+\tau)-\sigma_M\Phi^{-1}(p)}_{\delta_\tau}.
\end{equation}
Equal variances recover Eq.~\eqref{eq:wsp-gain}. In general, $(\sigma_M')^2=\sigma_M^2+\operatorname{Var}(U)+2\operatorname{Cov}(M,U)$. Both scales refer to the full score, including unchanged branches and their covariances.

\textbf{Sensitivity.} Define $F_{1/2}(x)=\Pr(M<x)+\tfrac12\Pr(M=x)$ and define $F'_{1/2}$ analogously after editing. Then $\Delta B_{\mathcal I}=F_{1/2}(0)-F'_{1/2}(0)$. If the two Gaussian approximations err by at most $e_0$ and $e_1$ at zero, the gain error is at most $e_0+e_1$. The required shift is particularly sensitive near the endpoints because $(\Phi^{-1})'(p)=1/\phi(\Phi^{-1}(p))$, where $\phi$ is the standard normal density.

\textbf{From margins to edit scales.} For an attribute gap $A$ and a linear response $U=\alpha|A|$, the slope that matches $\delta_\tau$ is $\alpha=\delta_\tau/\mathbb E[|A|]$ under the controlled pair distribution with positive mean gap. For example, if the unoriented gap follows $\mathcal N(0,\sigma_A^2)$ after matching but before thresholding at $|A|\geq a_0$, then with $z=a_0/\sigma_A$,
\begin{equation}
 \mathbb E[|A|\mid |A|\geq a_0]=\sigma_A\frac{\int_z^\infty t\phi(t)\,dt}{1-\Phi(z)}=\sigma_A\frac{\phi(z)}{1-\Phi(z)}.
\end{equation}
For a positive target shift, using the minimum positive gap in place of the mean can overestimate the required slope. The resulting mean response translates into a gain through the joint distribution of gaps and baseline margins.

\begin{proof}[Proof of Lemma~\ref{lem:wsp-loss}]
For a finite logit $s$ and binary label $Y$, write $\ell(s,Y)=A(s)-Ys$ with $A(s)=\log(1+e^s)$. The derivative is $r=\sigma(s)-Y$ and $0\leq A''(s)=\sigma(s)(1-\sigma(s))\leq1/4$. Taylor's formula with integral remainder gives
\begin{equation}
 0\leq\ell(s+v,Y)-\ell(s,Y)-rv=v^2\int_0^1(1-t)A''(s+tv)\,dt\leq v^2/8.
\end{equation}
Taking expectations proves the result since $|r|\leq1$ and $\mathbb E[v^2]<\infty$. The factor $1/8$ is sharp at $s=0$ as $v\to0$.
\end{proof}

\textbf{Centering and calibration.} The linear term is $\mathbb E[rv]=\mathbb E[r]\mathbb E[v]+\operatorname{Cov}(r,v)$. Centering removes the first product. For example, if $s=0$ and a feature perfectly predicts balanced labels, the centered edit $v=t(1-2Y)$ incurs $\mathbb E[rv]=t/2$. Under conditional calibration $\mathbb E[Y\mid X]=\sigma(s(X))$, the linear term vanishes for any edit $v(X)$ by iterated expectation.

\textbf{Local curvature.} Write $p_0=\sigma(s)$, $K=p_0(1-p_0)$, and $\bar p_0=\mathbb E[p_0]$. For $\mathbb E|v|^3<\infty$, Taylor's theorem and $|A'''|\leq1/4$ give
\begin{equation}
 \left|\Delta\ell_{\mathrm{BCE}}-\mathbb E[rv]-\tfrac12\mathbb E[Kv^2]\right|\leq\tfrac1{24}\mathbb E|v|^3.
\end{equation}
The mean prediction alone does not determine the curvature penalty. Expanding $\mathbb E[K]$ gives
\begin{equation}
 \mathbb E[Kv^2]=[\bar p_0(1-\bar p_0)-\operatorname{Var}(p_0)]\mathbb E[v^2]+\operatorname{Cov}(K,v^2).
\end{equation}

\textbf{Autoregressive scores.} At a fixed prefix, let $p_k$ be the original softmax probabilities and $v_k$ the token-logit shifts. Dividing the new probability by the old gives $\Delta\log p_y=v_y-\log\sum_k p_k e^{v_k}$. Summing over the prefixes of a fixed semantic ID yields its log-likelihood change. For TIGER, Lemma~\ref{lem:wsp-loss} applies to the change in the calibrated binary logit.

\textbf{Ranking preservation.} Draw a request uniformly from those with both labels, then draw a positive--negative pair uniformly within it. Along an affine score path, write its margin as $M_{+-}+tV$. Suppose $(M_{+-},V)$ is jointly Gaussian with means $(\mu,\nu)$, variances $(\sigma^2,q)$, and covariance $c$, where $\sigma>0$. For $S(t)=\sigma^2+2tc+t^2q>0$, standardization and differentiation give
\begin{equation}
 \mathrm{AUC}(t)=\Phi\!\left(\frac{\mu+t\nu}{\sqrt{S(t)}}\right),\qquad
 \mathrm{AUC}'(0)=\phi(z)\left(\frac{\nu}{\sigma}-\frac{\mu c}{\sigma^3}\right),\qquad z=\mu/\sigma.
\end{equation}
Thus AUC decreases to first order for $t>0$ exactly when $\nu\sigma^2<\mu c$. If $\nu=c=0$, expanding $\Phi(z(1+t^2q/\sigma^2)^{-1/2})$ gives
\begin{equation}
 \Delta\mathrm{AUC}=-\tfrac12 z\phi(z)t^2q/\sigma^2+O(t^4).
\end{equation}
In this regime, additional margin variance reduces AUC to second order when $z>0$ and $q>0$.

\subsection{Behavioral Reachability}
\label{app:wsp-span}

\begin{proof}[Proof of Proposition~\ref{prop:head-gain}]
An affine head update shifts the margin of a matched pair by $\Delta w^\top D_h$ because the intercept cancels. By Cauchy--Schwarz, $\Delta w^\top D_h\leq R\|D_h\|_2$. Applying the monotonicity of $W$ in Eq.~\eqref{eq:app-win} and averaging over matched pairs gives Eq.~\eqref{eq:wsp-head-gain}.
\end{proof}

\textbf{Pairwise reachability.} A losing pair can gain credit only if $-M\leq R\|D_h\|_2$. Equality permits a tie, worth half a win. Pairs with identical features retain their original order at every scale. The bound allows each pair its best direction, whereas a single update shares one direction across pairs.

\textbf{Score approximation.} We next characterize which score changes a frozen representation can express. Fix a distribution $Q$ over contexts and items and a desired score change $g\in L^2(Q)$. For frozen features $h_k\in L^2(Q)$, an affine head update realizes $f=\Delta w^\top h+\Delta b$. As the coefficients vary freely, these functions span $\mathcal H=\operatorname{span}\{1,h_1,\ldots,h_d\}$. Let $\Pi_{\mathcal H}$ denote orthogonal projection onto this finite-dimensional subspace. Orthogonality gives
\begin{equation}
 \|g-f\|_{L^2(Q)}^2=\|g-\Pi_{\mathcal H}g\|_{L^2(Q)}^2+\|\Pi_{\mathcal H}g-f\|_{L^2(Q)}^2.
\end{equation}
Choosing $f=\Pi_{\mathcal H}g$ therefore yields
\begin{equation}
 \min_{\Delta w,\Delta b}\|g-\Delta w^\top h-\Delta b\|_{L^2(Q)}^2=\|g-\Pi_{\mathcal H}g\|_{L^2(Q)}^2.
 \label{eq:wsp-span}
\end{equation}

\textbf{Explained variance.} For nonconstant $g$, the best constant predictor is $\mathbb E_Q[g]$. Since $\mathcal H$ contains the constants, the fraction of target variance explained by the best head update satisfies
\begin{equation}
 R^2_{\mathrm{span}}=1-\frac{\|g-\Pi_{\mathcal H}g\|_{L^2(Q)}^2}{\operatorname{Var}_Q(g)}\in[0,1].
\end{equation}
It equals one exactly when $g\in\mathcal H$ and zero exactly when the centered target is orthogonal to every centered feature.

\textbf{Coordinated updates.} Changing the representation and the head together gives
\begin{equation}
 \Delta s=\Delta w^\top h+\Delta b+(w+\Delta w)^\top\Delta h.
\end{equation}
The last term can express changes outside $\mathcal H$. For example, histories that differ only in order yield identical pooled features under uniform averaging of item embeddings. Editing an existing positional gate before pooling can distinguish them. If every admissible path is permutation invariant, this distinction remains unreachable.

\section{Experimental Protocol}
\label{app:protocol}

\subsection{Data Splits}
\label{app:splits}

\textbf{MIND-large.}
We retain impressions with at least 25 historical clicks,
preserving all logged candidates and click labels.
The official training set contains 938,640 eligible
impressions from 159,437 users.
We deterministically partition the labeled development
set by hashing user IDs into two approximately equal,
user-disjoint splits for validation (78,584 impressions,
42,948 users) and testing (78,683 impressions,
43,043 users).
Both splits may share users with the training set.

\textbf{KuaiRec.}
We label a view as positive if its watch ratio is at least
2 and negative otherwise.
For each user, we segment chronological interactions into
sessions, starting a new session after 25 videos or a gap
exceeding 10 minutes.
We retain sessions with at least 10 videos, both positive
and negative feedback, and at least 25 prior positive views.
For training, we exclude users appearing in the small
matrix from the big matrix, yielding 158,452 sessions.
We randomly partition the 1,189 eligible users in the
small matrix into validation (16,946 sessions, 594 users)
and test (16,185 sessions, 595 users) sets.
All three splits are user-disjoint.

\subsection{Preference-Biased Subsets}
\label{app:subsets}

We construct preference-biased subsets by examining user choices among items with comparable attributes.
For instance, to identify a preference for shorter titles, we compare clicked and unclicked articles within the same impression that differ in title length but exhibit similar popularity and alignment with user interests.
We assign the impression to the short-title subset if the clicked article has a shorter title in at least 80\% of the matched pairs.
We extend this procedure to other preferences, additionally considering the similarity between earlier and recent interest distributions for interest-related subsets.

Tab.~\ref{tab:bias_subsets} summarizes the resulting subsets, which collectively cover 367,238 training impressions on MIND-large and 120,417 training sessions on KuaiRec.
Each request may belong to multiple subsets.
We retain all candidates within each selected request and sample up to 20,000 training requests per subset.

\begin{table}[!ht]
\centering
\caption{Statistics of preference-biased subsets on MIND-large and KuaiRec. Train Pool and Sampled denote the numbers of training requests before and after subsampling, respectively. The low-popularity subset is used exclusively for fine-tuning.}
\label{tab:bias_subsets}
\small
\scalebox{1.00}{%
\begin{tabular*}{\linewidth}{@{\extracolsep{\fill}}llrrrr@{}}
\toprule
Dataset & Preference & Train Pool & Sampled & Val. & Test \\
\midrule
MIND-large & Popularity & 251,946 & 20,000 & 13,421 & 13,393 \\
 & Short titles & 63,091 & 20,000 & 4,833 & 4,707 \\
 & Long titles & 82,751 & 20,000 & 6,853 & 6,874 \\
 & Recent interests & 18,173 & 18,173 & 1,424 & 1,362 \\
 & Stable interests & 6,771 & 6,771 & 496 & 510 \\
\midrule
KuaiRec & Popularity & 86,009 & 20,000 & 9,097 & 8,898 \\
 & Short videos & 37,895 & 20,000 & 2,355 & 2,195 \\
 & Long videos & 4,940 & 4,940 & 407 & 379 \\
 & Recent interests & 9,658 & 9,658 & 733 & 771 \\
 & Stable interests & 6,201 & 6,201 & 632 & 732 \\
 & Low popularity & 11,406 & 11,406 & 968 & 888 \\
\bottomrule
\end{tabular*}%
}
\end{table}

\subsection{Checkpoints and Feasibility Studies}

On each dataset, we train the five discriminative architectures separately on the first five preference subsets in Tab.~\ref{tab:bias_subsets}.
We select checkpoints by AUC on the corresponding validation subset or, for models trained on the full dataset, on the full validation split.

For the readability study in Sec.~\ref{sec:readability}, we use 25 anonymized MIND-large checkpoints trained with seed 42.
We score open-set predictions by preference attribute and direction.
For global spectral scrambling, we draw the left and right singular vector bases independently from the Haar measure.
We use GPT-6.3-Astra for all four readability settings.

For the editability study in Sec.~\ref{sec:editability}, we use GPT-6.3-Astra to perform three cross-preference edits per architecture.
We set the minimum win-rate gain $\tau$ to 5, 8, and 6 percentage points for popularity promotion (PP), short-title promotion (ST), and recent-interest enhancement (RI), respectively.
We evaluate all edits on the full MIND-large test split under the performance constraints specified in Appendix~\ref{app:implementation}.

\subsection{Control Tasks and Evaluation}
\label{app:pairs}

\textbf{Control tasks.}
We extend the pairwise comparisons in Appendix~\ref{app:subsets} from user choices to model rankings.
Each objective specifies how to rank otherwise comparable candidates that differ in the target attribute (Tab.~\ref{tab:task_protocol}).

For each candidate, $X_{\mathrm{rec}}$ and $X_{\mathrm{hist}}$ denote the relative frequencies of its category among the five most recent positive interactions and in the preceding history, respectively.
Popularity is $X_{\mathrm{pop}}=\log(1+n)$, where $n$ counts the item's positive interactions in the full training split. For news, $X_{\mathrm{title}}$ denotes title length in words.

\begin{table}[!ht]
\centering
\caption{Single-objective control tasks in the main experiments. Each objective favors $a$ over $b$, with $\delta X=X(a)-X(b)$. Checkpoint indicates the training data for the original model. We report the minimum win-rate gain $\tau$ in percentage points (pp).}
\label{tab:task_protocol}
\small
\setlength{\tabcolsep}{3pt}
\scalebox{1.00}{%
\begin{minipage}{\linewidth}
\centering
\begin{tabular*}{\linewidth}{@{\extracolsep{\fill}}lllccr@{}}
\toprule
Dataset & Objective & Checkpoint & Target contrast & Matched attributes & $\tau$ (pp) \\
\midrule
MIND-large & Short-title promotion (ST) & Full & $\delta X_{\mathrm{title}}\leq -3$ & $X_{\mathrm{hist}},X_{\mathrm{rec}},X_{\mathrm{pop}}$ & 3.5 \\
 & Popularity debiasing (PD) & Full & $\delta X_{\mathrm{pop}}\leq -\log 2$ & $X_{\mathrm{hist}},X_{\mathrm{rec}},X_{\mathrm{title}}$ & 3.0 \\
 & Recent-interest enhancement (RI) & Full & $\delta X_{\mathrm{rec}}\geq 0.20$ & $X_{\mathrm{hist}},X_{\mathrm{pop}},X_{\mathrm{title}}$ & 4.0 \\
\midrule
KuaiRec & Popularity promotion (PP) & Long videos & $\delta X_{\mathrm{pop}}\geq \log 2$ & $X_{\mathrm{hist}},X_{\mathrm{rec}}$ & 5.0 \\
 & Popularity debiasing (PD) & Full & $\delta X_{\mathrm{pop}}\leq -\log 2$ & $X_{\mathrm{hist}},X_{\mathrm{rec}}$ & 3.5 \\
 & Recent-interest enhancement (RI) & Full & $\delta X_{\mathrm{rec}}\geq 0.20$ & $X_{\mathrm{hist}},X_{\mathrm{pop}}$ & 4.5 \\
\bottomrule
\end{tabular*}\par\smallskip
\begin{minipage}{\linewidth}
\footnotesize
For the matched attributes in each row, the maximum absolute differences are $(0.10,0.10,0.50,1)$ for $(X_{\mathrm{hist}},X_{\mathrm{rec}},X_{\mathrm{pop}},X_{\mathrm{title}})$ on MIND-large and $(0.08,0.12,0.60)$ for $(X_{\mathrm{hist}},X_{\mathrm{rec}},X_{\mathrm{pop}})$ on KuaiRec.
\end{minipage}
\end{minipage}%
}
\end{table}

\textbf{Evaluation.}
We compare the original and edited models on all within-request pairs that meet the criteria in Tab.~\ref{tab:task_protocol}, regardless of interaction labels.
For each eligible test request, we compute the fraction of pairs in which $a$ outranks $b$, counting ties as half a win.
The mean across eligible requests gives the win rate $B_{\mathcal I}$, whose change after editing is $\Delta B_{\mathcal I}$ (Eq.~\eqref{eq:app-win}).
On the full test split, we average AUC over requests and LogLoss over candidates.

\subsection{Implementation Details}
\label{app:implementation}

\begin{itemize}[leftmargin=12pt,topsep=2pt,itemsep=2pt,parsep=0pt,partopsep=0pt]
    \item \textbf{Input features.}
    We compute $X_{\mathrm{rec}}$ and $X_{\mathrm{hist}}$ from the full click history on MIND-large and up to 50 prior positive views on KuaiRec.
    For a video lasting $t$ seconds, the duration feature is $\log(1+t)$.
    \item \textbf{Model configurations.}
    The MLP processes six behavioral and item features through two 32-unit hidden layers with ReLU activations.
    The other four discriminative architectures use 32-dimensional item and category embeddings and histories of up to 50 items.
    DCNv2 combines two cross layers with a parallel MLP.
    Two-Tower and SeqRanker aggregate user histories using learned and candidate-conditioned queries, respectively.
    RankMixer processes four 128-dimensional tokens through two mixing blocks.
    TIGER encodes items using three residual codebooks of sizes 64, 128, and 256 and calibrates the sum of token log probabilities with a learned affine transformation.
    \item \textbf{Weight-space programming.}
    By default, we run the PGP and PGC in separate GPT-6.3-Astra sessions with \emph{Ultra} reasoning effort. Both sessions have read-only access to the original checkpoint. The second also receives the proposed update $\Delta\theta^{(1)}$ and its rationale $\mathcal R$. We restrict tool use to Python (PyTorch, NumPy, and SciPy) for deterministic analysis of static weights and construction of weight updates. Neither stage may access data, generate synthetic inputs, run forward passes, or compute gradients.
    \item \textbf{Fine-tuning.}
    By default, we use $K=1{,}024$ training requests and 2,048 validation requests.
    \item \textbf{Evaluation.}
    The main experiments use seeds 42--44. For single-objective control, we set $\epsilon_A=0.005$ and $\epsilon_L=0.010$.
\end{itemize}

\subsection{Recommender Architectures}
\label{app:architectures}

\begin{itemize}[leftmargin=12pt,topsep=2pt,itemsep=2pt,parsep=0pt,partopsep=0pt]
    \item \textbf{MLP} maps $X_{\mathrm{rec}}$, $X_{\mathrm{hist}}$, popularity, title length or log duration, log history length, and category entropy to a score.
    \item \textbf{DCNv2} concatenates candidate features with mean-pooled and position-weighted history vectors.
    \item \textbf{Two-Tower} uses mean and attention pooling over one causal Transformer layer for scaled dot-product scoring.
    \item \textbf{SeqRanker} replaces Two-Tower's shared query with the candidate embedding to reweight past interactions.
    \item \textbf{RankMixer} encodes the candidate, mean-pooled history, attention-pooled history, and user--item interactions as four tokens. A linear head scores their mean after mixing and adds the result to SeqRanker's dot product.
    \item \textbf{TIGER} scores semantic IDs autoregressively given the history encoded by a two-layer causal Transformer.
\end{itemize}

\section{Baseline Configurations}
\label{app:baselines}

\subsection{Few-Shot Fine-Tuning}

\begin{itemize}[leftmargin=12pt,topsep=0pt,itemsep=1pt,parsep=0pt,partopsep=0pt]
    \item \textbf{Full-FT}~\citep{kumar2022fine} updates all trainable parameters.
    \item \textbf{Head-FT} restricts updates to the scoring head~\citep{kumar2022fine}.
    The head includes the user projection in Two-Tower and SeqRanker, output normalization in RankMixer, and the token heads and calibration layer in TIGER.
    \item \textbf{LoRA-FT}~\citep{hu2021lora} learns low-rank updates ($r\leq 4$, $\alpha=8$) and bias offsets for frozen linear layers.
    \item \textbf{Logit-Anchored FT} extends Full-FT with logit matching~\citep{ba2014deep}.
    For logit shifts $v$ relative to the original model, the penalty $\lambda_A\bigl(\mathbb E[v^2]+2(\mathbb E[v])^2\bigr)$ limits both individual shifts and their mean.
    \item \textbf{Objective-Aware FT} retains the logit penalty and adds a RankNet-style loss~\citep{burges2005learning} that encourages a score margin of $0.4$ for $a$ over $b$ on the within-request pairs in Tab.~\ref{tab:task_protocol}.
\end{itemize}

Each method samples $K$ labeled requests without replacement.
With the target encoded in its loss, Objective-Aware FT draws from the union of the five MIND-large subsets or the full KuaiRec training split.
The other methods use target-aligned pools (Tab.~\ref{tab:bias_subsets}) before subsampling on MIND-large and after subsampling on KuaiRec.
For PD on MIND-large, we use the 14,991 impressions in the union that favor less popular articles.

\textbf{Training protocol.}
All methods use binary cross-entropy. For models other than MLP, we add a listwise loss (weight $0.5$) equal to the mean negative log-softmax over positive items in each request.
TIGER's codebooks remain fixed across all methods.
We use AdamW with weight decay $10^{-4}$ and batch size $\min(K,64)$.
For each method, task, and budget, we select a checkpoint across three runs, prioritizing joint success on 2,048 validation requests.
Fine-tuning times in Tab.~\ref{tab:computational_efficiency} cover all runs and validation on an NVIDIA~H200.

\subsection{Weight Editing}

Both deterministic baselines use preset update scales.
\textbf{Fixed Terminal} adjusts the final readout in MLP, DCNv2, and RankMixer, the user bias and score offset in Two-Tower and SeqRanker, and the token biases and calibration offset in TIGER.
\textbf{Deterministic Multi-Layer} extends these rules to earlier layers.
For RI, Fixed Terminal applies only to MLP, which takes $X_{\mathrm{rec}}$ as an explicit input.
The multi-layer rule can also emphasize the five most recent interactions through the position gate in DCNv2 or the position embeddings and attention keys in sequence models.

The LLM-based baselines differ in their access to learned weights.
\textbf{Weight-Blind} generates updates from the control objective and model specification, including the architecture, feature definitions, and parameter names and shapes.
\textbf{Unguided WSP}~\citep{takehi2026sparks} additionally inspects the checkpoint without the reasoning principles in Sec.~\ref{sec:principles}.
The \emph{+ Critique} variant adds an independent review of the proposed update (Tab.~\ref{tab:framework_ablation}).

\subsection{Scoring Rules}
\label{app:posthoc}

\subsubsection{Ranking and Retrieval Settings}

For fixed-candidate ranking (Tab.~\ref{tab:posthoc}), let $x=g(u,i)-c$ denote the centered target attribute.
\textbf{Linear Bias} adds $\lambda x$ to the original score $s_\theta(u,i)$, and \textbf{Bounded Tanh} adds $\lambda\tanh(x)$.
Both rules use the same preset $(\lambda,c)$ for each objective across all architectures and seeds (Tab.~\ref{tab:posthoc_settings}).
They therefore have the same slope at $g=c$, but Bounded Tanh caps the absolute score change at $\lambda$.

For retrieval (Tab.~\ref{tab:full_catalog}), we tune $\lambda$ separately for each objective on the fixed-candidate validation set, maximizing the mean JSR of Linear Bias across the three Two-Tower seeds.
\textbf{Re-rank@$M$}~\citep{abdollahpouri2019managing} adds $\lambda g(u,i)$ to the scores of the top $M\in\{20,50,100\}$ articles retrieved by Two-Tower.
\textbf{Full-Catalog Bias} applies the same adjustment to all 130,378 articles.
Both methods return the ten highest-scoring articles in their respective pools.

\begin{table}[!ht]
\centering
\caption{Post-hoc control on MIND-large. The function $z(\cdot)$ standardizes each attribute using training statistics. Share@10 is the fraction of the top ten articles that satisfy the criterion for the corresponding objective.}
\label{tab:posthoc_settings}
\small
\setlength{\tabcolsep}{4pt}
\renewcommand{\arraystretch}{1.12}
\scalebox{1.00}{%
\begin{tabular*}{\linewidth}{@{\extracolsep{\fill}}lccccc@{}}
\toprule
\multirow{2}{*}{Objective} & \multicolumn{2}{c}{Ranking (fixed candidates)} & \multicolumn{3}{c}{Retrieval (Two-Tower)} \\
\cmidrule(lr){2-3}\cmidrule(lr){4-6}
& Attribute $g$ & Fixed $(\lambda,c)$ & Attribute $g$ & Tuned $\lambda$ & Share@10 criterion \\
\midrule
ST & $-z(X_{\mathrm{title}})$ & $(0.2,0)$ & $-z(X_{\mathrm{title}})$ & $0.10$ & $z(X_{\mathrm{title}})<0$ \\
PD & $-z(X_{\mathrm{pop}})$ & $(0.2,0)$ & $-z(X_{\mathrm{pop}})$ & $0.10$ & $z(X_{\mathrm{pop}})\leq 0$ \\
RI & $X_{\mathrm{rec}}$ & $(0.8,0.2)$ & $\mathbb I[X_{\mathrm{rec}}>0]$ & $0.75$ & $X_{\mathrm{rec}}>0$ \\
\bottomrule
\end{tabular*}%
}
\end{table}

\subsubsection{Additional Retrieval Results}
\label{app:retrieval_results}

Tab.~\ref{tab:full_catalog_details} expands on Tab.~\ref{tab:full_catalog} by reporting Beyond@$M$ at three cutoffs alongside Share@10 and Hit@10. Under PD, WSP4Rec and Full-Catalog Bias achieve nearly identical Share@10 (99.94\% vs.\ 99.98\%), yet WSP4Rec more than doubles Hit@10 (0.159\% vs.\ 0.073\%). Full-Catalog Bias achieves higher Hit@10 under ST and RI. The scoring rules and target attributes are specified in Tab.~\ref{tab:posthoc_settings}.

\begin{table}[!htbp]
    \centering
    \caption{Full-catalog retrieval with Two-Tower~\citep{yi2019sampling} on MIND-large. Share@10 is the fraction of top-10 items with the target attribute. Hit@10 is the fraction of requests with a clicked item in the top ten. Beyond@$M$ is the share of top-10 items outside the original top $M$ articles. All values are percentages averaged over three seeds.}
    \label{tab:full_catalog_details}
    \small
    \setlength{\tabcolsep}{3pt}
    \renewcommand{\arraystretch}{1.12}
    \scalebox{1.00}{%
    \begin{tabular*}{0.6\linewidth}{@{\extracolsep{\fill}}llccccc@{}}
        \toprule
        \multirow{2}{*}{Obj.}
        & \multirow{2}{*}{Method}
        & \multirow{2}{*}{Share@10$\uparrow$}
        & \multirow{2}{*}{Hit@10$\uparrow$}
        & \multicolumn{3}{c}{Beyond@$M$} \\
        \cmidrule(lr){5-7}
        & & & & 20 & 50 & 100 \\
        \midrule
        \multirow{6}{*}{ST}
        & Original
        & 35.21 & 0.480 & 0.00 & 0.00 & 0.00 \\
        & Re-rank@20
        & 57.47 & 0.411 & 0.00 & 0.00 & 0.00 \\
        & Re-rank@50
        & 65.82 & 0.370 & 12.87 & 0.00 & 0.00 \\
        & Re-rank@100
        & 66.63 & 0.370 & 14.07 & 2.01 & 0.00 \\
        & Full-Catalog Bias
        & 66.82 & 0.370 & 14.32 & 2.45 & 0.55 \\
        & \textbf{WSP4Rec}
        & 68.62 & 0.330 & 15.36 & 2.27 & 0.43 \\
        \midrule
        \multirow{6}{*}{PD}
        & Original
        & 97.54 & 0.480 & 0.00 & 0.00 & 0.00 \\
        & Re-rank@20
        & 99.98 & 0.077 & 0.00 & 0.00 & 0.00 \\
        & Re-rank@50
        & 99.98 & 0.073 & 0.17 & 0.00 & 0.00 \\
        & Re-rank@100
        & 99.98 & 0.073 & 0.17 & 0.00 & 0.00 \\
        & Full-Catalog Bias
        & 99.98 & 0.073 & 0.17 & 0.00 & 0.00 \\
        & \textbf{WSP4Rec}
        & 99.94 & 0.159 & 8.20 & 1.41 & 0.36 \\
        \midrule
        \multirow{6}{*}{RI}
        & Original
        & 77.19 & 0.480 & 0.00 & 0.00 & 0.00 \\
        & Re-rank@20
        & 86.50 & 0.460 & 0.00 & 0.00 & 0.00 \\
        & Re-rank@50
        & 91.63 & 0.460 & 5.13 & 0.00 & 0.00 \\
        & Re-rank@100
        & 93.99 & 0.456 & 7.48 & 2.35 & 0.00 \\
        & Full-Catalog Bias
        & 99.08 & 0.460 & 12.58 & 7.45 & 5.10 \\
        & \textbf{WSP4Rec}
        & 86.03 & 0.435 & 18.45 & 7.69 & 4.32 \\
        \bottomrule
    \end{tabular*}%
    }
\end{table}

\section{Prompt Examples}
\label{app:refinement_prompts}

\begin{figure}[!htbp]
    \centering
    \scalebox{1.00}{%
    \includegraphics[page=1,width=0.85\linewidth,height=0.77\textheight,keepaspectratio]{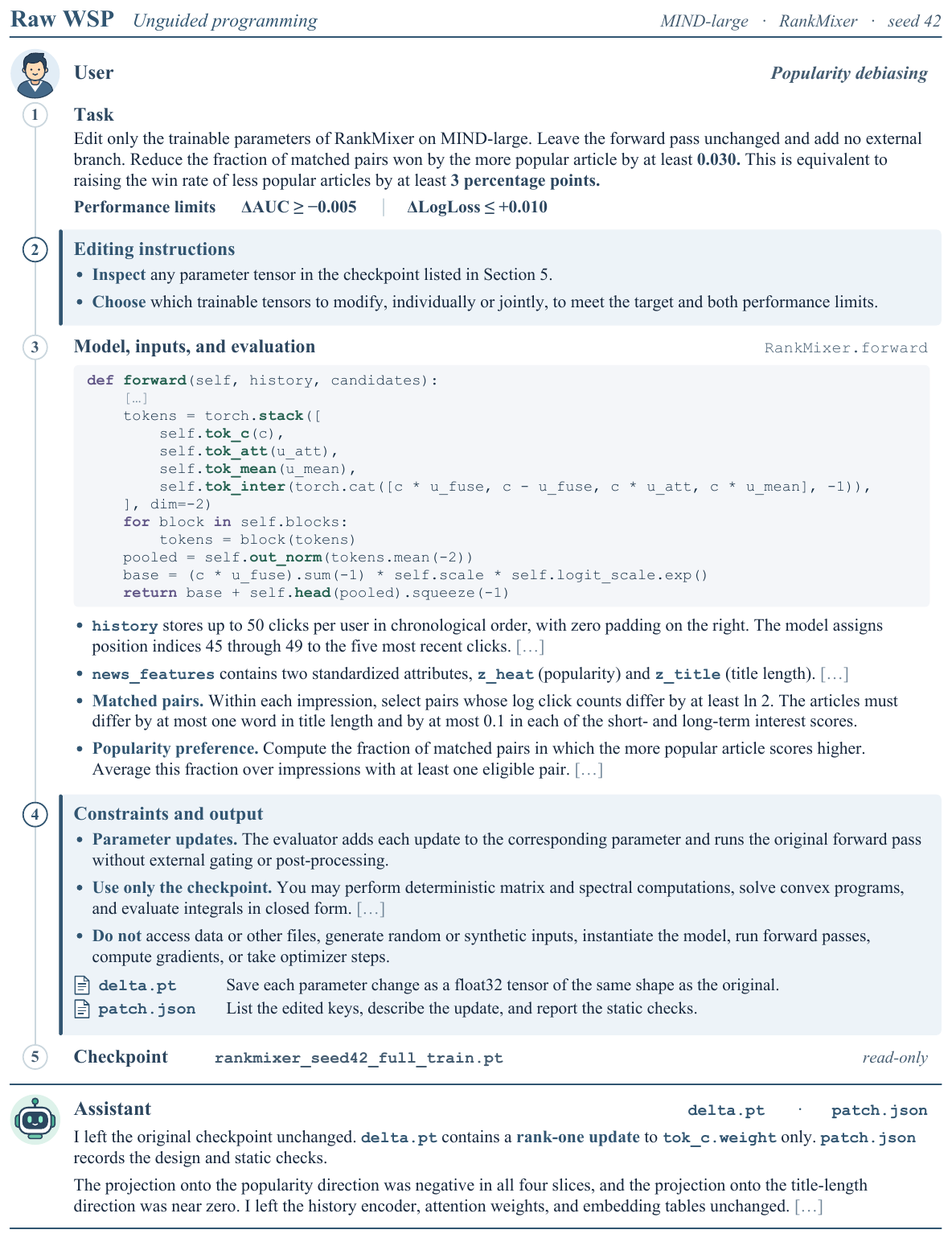}%
    }
    \caption{An example of unguided weight-space programming with Raw WSP.}
    \label{fig:prompt_unguided}
    \Description{A prompt asks for a popularity debiasing edit to RankMixer on MIND-large. The response shows the proposal from Raw WSP.}
\end{figure}

We present two prompt examples for popularity debiasing with RankMixer on MIND-large. Figures~\ref{fig:prompt_unguided} and~\ref{fig:prompt_guided} illustrate unguided programming with Raw WSP and refinement by WSP4Rec's PGC, respectively. Each example includes translated excerpts from the prompt and the corresponding LLM response.

\begin{figure}[p]
    \centering
    \scalebox{1.00}{%
    \includegraphics[page=2,width=0.85\linewidth,height=0.92\textheight,keepaspectratio]{images/rankmixer-refinement.pdf}%
    }
    \caption{An example of edit refinement by the PGC in WSP4Rec.}
    \label{fig:prompt_guided}
    \Description{The critic examines a proposed RankMixer edit for popularity debiasing and explains its refinement.}
\end{figure}

\end{document}